\documentclass[aps,prb,reprint,superscriptaddress,nofootinbib,floatfix]{revtex4-2}
\usepackage[T1]{fontenc}
\usepackage{amsmath,amssymb,graphicx,booktabs,hyperref}
\hypersetup{colorlinks=true,linkcolor=blue,citecolor=blue,urlcolor=blue}
\usepackage{xcolor}

\begin{document}

\title{Coherent-core simulation of interacting fermionic dynamics}

\author{Pablo Bermejo}
\affiliation{Donostia International Physics Center, Paseo Manuel de Lardizabal 4, E-20018 San Sebasti\'an, Spain}
\affiliation{Department of Applied Physics, University of the Basque Country (UPV/EHU), 20018 San Sebasti\'an, Spain}
\author{M. Cerezo}
\email{cerezo@lanl.gov}
\affiliation{Information Sciences, Los Alamos National Laboratory, Los Alamos, NM 87545, USA}

\begin{abstract}
We use our coherent-core simulation (CCS) framework to simulate the dynamics of one- and two-dimensional Fermi--Hubbard models studied on IBM and Google's Willow quantum processors, respectively, with up to 120 qubits. Rather than evolving the entire lattice, we exploit its geometry and the conservation of particle number to perform calculations on different coherent subsystems and combine their predictions to account for correlations between them. For the 120-mode chain, we calculate all one- and two-mode occupation correlators in approximately 4.97--6.56 seconds on a laptop GPU, over 5400 and 490 times faster than matrix product operator and temporal matrix product state simulations, respectively, and 25--33 times faster than the reported IBM quantum device execution time. For the two-dimensional model, we calculate all one- and two-mode occupation correlators for lattices of up to 72 fermionic modes. On the 32-mode benchmark, CCS reduces the error in the staggered magnetization by factors of approximately 114 and 6 relative to Majorana propagation and Patchwork Propagation, respectively, while using substantially less reported memory. Interestingly, for the one-dimensional chain CCS reproduces a late-time increase in the magnetization observed experimentally but missed by lower-bond-dimension tensor-network simulations. Conversely, for the two-dimensional lattice both CCS and Patchwork Propagation predict an increase absent from the experimental data. Our results demonstrate the potential of CCS for studying interacting fermionic dynamics and assessing the accuracy of large quantum simulations.
\end{abstract}
\maketitle

\section{Introduction}
The simulation of the dynamics of interacting fermions is one of the problems for which we hope to find practical applications of quantum computers~\cite{wecker2015solving,clinton2021hamiltonian,jafarizadeh2025recipe}. Of particular interest is the simulation of the Fermi--Hubbard model, wherein the competition between the hopping of the fermions and their on-site interactions gives rise to correlations that can make the many-body wavefunction difficult to represent classically~\cite{bartschi2024potential,arovas2022hubbard,qin2022hubbard}.

Recently, the dynamics of the one-dimensional Fermi--Hubbard model were studied on an IBM quantum processor for chains of up to 60 sites (120 fermionic modes)~\cite{hartnett2026fast}. The experimental bitstrings were used to estimate the occupation of each fermionic mode and the joint occupation of every pair of modes. Subsequent classical simulations based on the time-dependent variational principle (TDVP) have shown that reproducing the dynamics at later evolution times requires considerably larger bond dimensions than those initially considered~\cite{rausch2026pushing}. Alternatively, the authors of Ref.~\cite{ouyang2026fast} have shown that one can reduce the computational cost of calculating these observables by resorting to matrix product operator propagation and by using transverse tensor-network contraction. Nevertheless, reproducing the full set of observables measured on the quantum processor still remains computationally demanding.

Then, the dynamics of a two-dimensional Fermi--Hubbard model have also been studied on Google's Willow quantum processor for lattices of up to $6\times6$ sites (72 fermionic modes)~\cite{alam2025programmable}. While classical simulations based on Majorana propagation and matrix product states showed good agreement with the experiment in certain parameter regimes, predicting the dynamics in the strongly interacting regime proved considerably more challenging. In a recent effort to extend the reach of classical simulations, the authors of Ref.~\cite{rudolph2026exploiting} developed a method called Patchwork Propagation (PwP), wherein the geometry of the lattice guides the truncation of the fermionic operator expansion. Interestingly, while the predictions of PwP are in good agreement with the experimental data at short evolution times, they exhibit a late-time increase in the staggered magnetization that is absent from the experiment. Thus, in both one and two dimensions, there is an interest in developing classical simulation methods that can independently assess the predictions of existing classical and quantum simulations.

\begin{figure*}[t]
    \centering
    \includegraphics[width=1\linewidth]{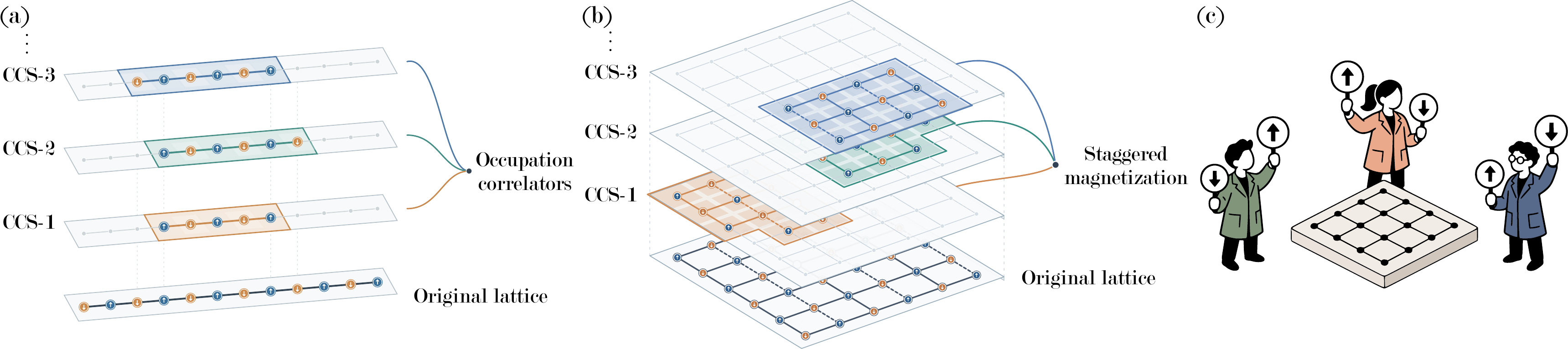}
    \caption{\textbf{Coherent-core simulation of interacting fermionic dynamics.}
(a),(b) We exploit the geometry of the one- and two-dimensional lattices to construct families of overlapping coherent cores, consisting of contiguous intervals and regions of different shapes, respectively. In each calculation, we retain the interacting quantum dynamics within the colored region while decoupling the remaining sites. The predictions obtained from these calculations are combined to account for correlations between different regions of the lattice.
(c) Comparing the predictions obtained from different classical simulation methods and quantum processors allows us to identify discrepancies and assess the accuracy of large-scale quantum simulations.}
    \label{fig:schematic}
\end{figure*}

Here we tackle this problem using the coherent-core simulation (CCS) framework introduced in our companion paper~\cite{bermejo2026coherent}. The idea behind CCS is to identify a subsystem within which we retain the joint quantum dynamics, while accounting for the influence of the remaining degrees of freedom at a lower computational cost. CCS has recently been shown to reproduce the out-of-time-order correlators measured on Google's Willow quantum processor with substantially higher accuracy than previously reported classical simulations and at a fraction of their computational cost~\cite{bermejo2026coherentotoc} (see also the independent work of~\cite{cardenes2026classical}). As schematically shown in Fig.~\ref{fig:schematic}, here we exploit both the geometry of the lattice and the conservation of the number of fermions of each spin species to perform calculations on different coherent subsystems and combine their predictions to account for correlations between different regions of the lattice. After assessing the accuracy of this approach on one- and two-dimensional lattices of 32 fermionic modes, we show that we can calculate all one- and two-mode occupation correlators of the 60-site chain on a laptop GPU at a fraction of the computational cost of previous classical and quantum simulations. We consider chains with and without a vacancy and investigate how the accuracy of the predicted correlations depends on the spatial separation between the fermionic modes. For the two-dimensional model, we calculate the same set of correlators for lattices of up to $6\times6$ sites, and show that CCS substantially reduces both the errors and the reported memory requirements of previous operator-propagation methods on the 32-mode benchmark. Interestingly, while for the 60-site chain CCS reproduces a late-time increase in the staggered magnetization observed experimentally and supported by higher-bond-dimension TDVP calculations, for the $6\times6$ lattice CCS and PwP predict an increase that is absent from the experiment. By studying the spatial distribution of the spin densities and their correlations, we find that the latter discrepancy extends throughout the lattice rather than being concentrated near the initial vacancy. Our results thus demonstrate the utility of CCS both for simulating the dynamics of interacting fermions and for independently assessing the accuracy of quantum simulations.

\section{Fermi--Hubbard dynamics}
\label{sec:models}
We consider a lattice $\Lambda$ with two fermionic modes per site. The Hamiltonian is given by
\begin{equation}
H=-J\sum_{\langle ij\rangle,\sigma} (s_{ij}c^\dagger_{i\sigma}c_{j\sigma}+s_{ij}^*c^\dagger_{j\sigma}c_{i\sigma})+U\sum_{i\in\Lambda}n_{i\uparrow}n_{i\downarrow},
\label{eq:ham}
\end{equation}
where $n_{i\sigma}=c^\dagger_{i\sigma}c_{i\sigma}$ and where $s_{ij}$ denotes the hopping phase on the bond $\langle ij\rangle$. The number of fermions of each spin species is conserved throughout the evolution. We initialize the system in an occupation-basis product state and denote the digitized evolution generated by $H$ as $U(t)$. We consider the following two settings.

\subsection{One-dimensional attractive model}
Following Ref.~\cite{hartnett2026fast}, we consider an open chain of $L$ sites, with $s_{ij}=1$ on all bonds and $U/J=-2$. The initial product state has one fermion per site, alternating in spin with site zero down. Thus $N_\uparrow=N_\downarrow=L/2$ for the even chains considered here. We study $L=16$ and $L=60$. Mode $q=2i$ denotes $(i,\uparrow)$ and $q=2i+1$ denotes $(i,\downarrow)$. The time evolution is discretized into 30 Trotter steps of duration $\Delta t=0.2/J$, with alternating forward and reversed gate orderings to achieve second-order accuracy over pairs of steps. We consider circuit depths spanning $0\leq Jt\leq6$. The quantum experiment uses 20,000 shots per depth, obtained from ten twirled instances of 2000 shots~\cite{hartnett2026fast}. For the 60-site chain we also consider the initial state with the spin-up fermion at site 29 removed, so that $(N_\uparrow,N_\downarrow)=(29,30)$.

\subsection{Two-dimensional repulsive model}
We also consider the setting of Ref.~\cite{alam2025programmable}, where the authors focus on an open square lattice of $L\times L$ sites with $s_{ij}=1$ for horizontal bonds and $s_{ij}=(-1)^{x_i}$ for vertical bonds. Here $(x_i,y_i)$ are the coordinates of site $i$ (starting at zero). Thus the product of the hopping signs around each plaquette is $-1$. We take $U/J=8$ and initialize the system in a N\'eel state with a hole at site $(L/2-1,L/2-1)$. In particular, for $L=4$ and $6$ we have $(N_\uparrow,N_\downarrow)=(7,8)$ and $(17,18)$, respectively. For each evolution time $t$ we construct a circuit with three symmetric product-formula steps of duration $t/3$ (see Appendix~\ref{app:circuits}). We reconstruct the logical sequence of hopping gates from Appendix D.2 of Ref.~\cite{alam2025programmable}.

\subsection{Observables}
For both models we consider the local spin densities and double occupancies,
\begin{equation}
m_i(t)=\langle n_{i\uparrow}-n_{i\downarrow}\rangle_t,\quad 
d_i(t)=\langle n_{i\uparrow}n_{i\downarrow}\rangle_t,
\end{equation}
and their corresponding spatial averages,
\begin{equation}
M_s(t)=\frac{1}{|\Lambda|}\sum_{i\in\Lambda}\eta_i m_i(t),\quad
D(t)=\frac{1}{|\Lambda|}\sum_{i\in\Lambda}d_i(t).
\label{eq:ms}
\end{equation}
Here $\eta_i=(-1)^{i+1}$ for the chain and $\eta_i=(-1)^{x_i+y_i}$ for the square lattice. Thus, in the absence of a vacancy, $M_s(0)=1$, whereas with a vacancy $M_s(0)=1-1/|\Lambda|$. For the square lattice we also consider the root-mean-square holon distance and the staggered spin second moment of Ref.~\cite{alam2025programmable},
\begin{align}
R_h(t)&=\left[\sum_i |\mathbf r_i-\mathbf r_0|^2 h_i(t)\right]^{1/2},\\
S_{\rm stag}(t)&=\frac{1}{|\Lambda|^2}\sum_{i,j\in\Lambda}\eta_i\eta_j\langle s_i s_j\rangle_t,
\label{eq:holonspin}
\end{align}
where $s_i=n_{i\uparrow}-n_{i\downarrow}$, $\mathbf r_0$ is the initial vacancy position and $h_i(t)=1-\langle n_{i\uparrow}\rangle_t-\langle n_{i\downarrow}\rangle_t+d_i(t)$ is the local holon density.  We calculate the spin products $\langle s_i s_j\rangle_t$ on nearest-neighbor bonds as well.

All these quantities can be calculated from the occupations $\langle n_p\rangle_t$ and joint occupations $\langle n_p n_q\rangle_t$ of the fermionic modes. Thus, our goal will be to compute these quantities for both geometries. When calculating the joint occupations of spatially separated modes, it is convenient to work with the connected density covariances
\begin{equation}
\Gamma_{pq}(t)=\langle n_pn_q\rangle_t-\langle n_p\rangle_t\langle n_q\rangle_t.
\label{eq:covariance}
\end{equation}
As we will see below, this allows us to exploit the spatial structure of the correlations when combining the predictions obtained on different coherent subsystems.

\section{Coherent-core simulation of interacting fermions}
\label{sec:framework}
\subsection{Constructing the coherent core}
Following the CCS framework introduced in Ref.~\cite{bermejo2026coherent}, we first seek a representation of the fermionic dynamics that allows us to identify the degrees of freedom whose joint evolution is most relevant to the observables of interest. For the Fermi--Hubbard models considered here, it is convenient to work in the spatial orbital basis, which preserves the locality of both the interactions and the observables. We thus exploit the geometry of the lattice to partition it into a coherent core $C$ and its complement $B$, which we refer to as the bath.

We consider two ways of constructing the coherent cores. First, for a given group of local observables, we include the sites on which these observables are supported and then incorporate additional sites according to their distance from them, retaining both spin modes of each site. In this way, different groups of observables can be associated with different coherent cores. Alternatively, we can construct a family of overlapping coherent regions covering the lattice (see Fig.~\ref{fig:schematic}). In one dimension these regions can naturally be chosen to be contiguous intervals, whereas in two dimensions we can consider regions of different shapes and sizes.

\subsection{Coherent evolution in particle-number sectors}
We next discuss how we account for the influence of the sites outside the coherent core. For a subset $S$ of sites, let $U_S(t)$ be the evolution obtained by restricting the circuit to gates supported entirely within $S$, retaining the order and parameters of the original gates. We initialize the sites in their corresponding occupation states and retain all quantum correlations generated within $S$ by this restricted evolution. In particular, since the restricted hopping and interaction gates conserve the particle number of each spin species within $S$, if $s=|S|$ and $N_\sigma(S)$ is the number of fermions of spin $\sigma$ initially in $S$, we can represent the state using
\begin{equation}
d_S=\binom{s}{N_\uparrow(S)}\binom{s}{N_\downarrow(S)}
\label{eq:sector}
\end{equation}
complex coefficients. That is, we do not need to represent the state in the full $2^{2s}$-dimensional Hilbert space. 

In both applications considered, for each subsystem we represent the state as a matrix indexed by the occupation bit strings of the two spin species. Hopping gates of a given spin species act on pairs of rows or columns of this matrix, while the on-site interactions introduce phases that depend on the occupations of both species. Then, observables diagonal in the occupation basis can be calculated from the probabilities of the coherently evolved state. In particular, let $A_{ui}$ and $B_{di}$ be the binary occupation tables for the two spin species, and $P_{ud}=|\Psi_{ud}|^2$ the probability matrix. The opposite-spin joint occupations are the entries of $A^T P B$. The same-spin joint occupations follow from the row column sums of $P$. 

\subsection{Accounting for the environment}
Consider first the calculation of an observable $O_i$ supported on site $i$ within the core. We denote by $F_i(S)$ the expectation value of $O_i$ obtained by evolving the subsystem $S$, with $C\subseteq S\subseteq\Lambda$. Our simplest approximation is to calculate $F_i(C)$, i.e., neglect the influence of the bath. We can then account for the effect of a bath site $x$ by performing a second coherent calculation in which this site is included in the core. Given two bath sites $x$ and $y$, following Ref.~\cite{bermejo2026coherent} we construct the corrected prediction
\begin{equation}
F_i^{(1)}=F_i(C\cup\{x\})+F_i(C\cup\{y\})-F_i(C).
\label{eq:h1}
\end{equation}
The contribution arising from treating both sites coherently, beyond their separate contributions, is
\begin{equation}
\begin{aligned}
\Delta_{xy}F_i(C)={}&F_i(C\cup\{x,y\})-F_i(C\cup\{x\})\\
&-F_i(C\cup\{y\})+F_i(C).
\end{aligned}
\label{eq:h2}
\end{equation}
More generally, given a subset $A$ of bath sites, we define
\begin{equation}
\Delta_A F_i(C)=\sum_{R\subseteq A}(-1)^{|A|-|R|}F_i(C\cup R).
\label{eq:mobius}
\end{equation}
Retaining bath corrections up to order $h$, we obtain
\begin{equation}
    F_i^{(h)} =
    \sum_{\substack{A\subseteq B\\ |A|\leq h}}
    \Delta_A F_i(C).
\end{equation}
Note that by including all possible subsets of bath sites we recover the full-system result. In what follows, we denote by $q+\mathrm{H}h$ the calculations where we start from a coherent core of $q=2|C|$ fermionic modes and account for the influence of the bath up to order $h$. Thus, the largest coherent subsystem contains at most $q+2h$ modes. While we have illustrated this construction for single-site observables, it readily extends to observables supported on several sites by including their support in the core. The idea of accounting for the influence of the environment through the contributions of increasingly large subsets of bath degrees of freedom has also been explored in the context of spin-bath dynamics~\cite{witzel2006quantum,yang2008quantum}.

When calculating a spatial average, such as those in Eq.~\eqref{eq:ms}, another possibility is to construct a family of overlapping coherent regions $\mathcal P$. Let $F(S)$ denote the contribution of the sites in $S$ to the observable, calculated using $U_S(t)$ and normalized by $|\Lambda|$ rather than by $|S|$. For an individual local measurement we instead define $F(S)=0$ if its support is not contained in $S$. For every subset $S$ we can define its connected contribution as
\begin{equation}
W(S)=\sum_{R\subseteq S}(-1)^{|S|-|R|}F(R),
\label{eq:weight}
\end{equation}
with $F(\varnothing)=0$. In this way, we can write $F(\Lambda)=\sum_{S\subseteq\Lambda}W(S)$. Rather than retaining all these contributions, we choose to retain only those for which $S$ is contained in at least one of the regions in $\mathcal P$. Defining $\mathcal K=\{S:\ S\subseteq P\text{ for some }P\in\mathcal P\}$, we obtain
\begin{equation}
F^{\mathrm{CCS}}=\sum_{S\in\mathcal K}W(S)=\sum_R a_R F(R),
\label{eq:union}
\end{equation}
where the $a_R$ are integers obtained through inclusion--exclusion (see Appendix~\ref{app:expansion}). For two overlapping regions $X$ and $Y$ the prediction is simply $F(X)+F(Y)-F(X\cap Y)$. This construction corresponds to a numerical linked-cluster expansion~\cite{rigol2006numerical,mallayya2018quantum,gan2020numerical,richter2020quantum,richter2022many}, which here we use to combine the predictions obtained on different coherent regions of a finite lattice.  Importantly, we note that the bath sites are treated as decoupled in each constituent calculation. It is the sum of the connected corrections that accounts for their influence. 

Next, we note that the two constructions presented above are related. For the same local observable, extending $F_i(S)$ by zero when $i\notin S$ and denoting its weights in Eq.~\eqref{eq:weight} by $W_i(S)$, one obtains
\begin{equation}
\Delta_A F_i(C)=\sum_{T\subseteq C}W_i(T\cup A)\,,
\label{eq:bath_linked}
\end{equation}
where we take $F([a,b])=0$ for $a>b$. Thus, increasing the order of the bath corrections retains additional weights according to the number of sites outside the parent core, whereas selecting overlapping regions retains weights according to their spatial supports. Both constructions correspond to different truncations of the same exact expansion (Appendix~\ref{app:expansion}).

Interestingly, these constructions can also be understood in terms of the real-time path integral of the dynamics~\cite{feynman2000theory,kamenev2009keldysh}. Rather than truncating the expansion according to the number of interactions, we group its contributions according to their spatial supports. Each weight $W_i(S)$ then accounts for the dynamical contributions associated with the set of sites $S$, while the bath corrections $\Delta_A F_i(C)$ account for those involving precisely the subset $A$ of bath sites. In this way, we retain contributions to all orders in the interactions within the spatial supports included in our calculations (see Appendix~\ref{app:expansion}).

For the one-dimensional chain, these constructions take a particularly simple form. For observables consisting of single-site terms, such as the local spin densities, double occupancies, and their spatial averages, the weights associated with disconnected subsets of sites vanish since the restricted evolution factorizes over disconnected components. The same holds for connected density covariances, with $F(S)$ defined as the covariance calculated within $S$ if both modes are present and zero otherwise. Thus, the only nonvanishing weights are associated with intervals, and Eq.~\eqref{eq:weight} reduces to
\begin{equation}
\begin{split}
W([a,b])={}&F([a,b])-F([a+1,b])\\
&-F([a,b-1])+F([a+1,b-1]).
\end{split}
\label{eq:interval}
\end{equation}
Summing over intervals of width at most $W$ telescopes to the width-$W$ placements minus the interior width-$(W-1)$ placements. At $W=L$ this gives the exact full-interval result. We give the derivation in Appendix~\ref{app:expansion}. In two dimensions the same expansion is used with families of overlapping regions of different geometries.

Taken together, one can see that there are two different ways in which we can refine a calculation of this form. We can enlarge the coherent subsystems, or we can account for a larger number of the connected contributions. In particular, a family containing some large subsystems need not account for all correlations involving fewer sites. Conversely, for a fixed parent we can increase the order of the bath corrections without changing the choice of the degrees of freedom on which we measure the observable.

\subsection{Reconstructing the occupation correlators}
\label{sec:density}

In both geometries, we reconstruct the joint occupations of every pair of modes from the individual occupations and the connected density covariances,
\begin{equation}
\langle n_pn_q\rangle^{\mathrm{CCS}}
=\Gamma_{pq}^{\mathrm{CCS}}
+\langle n_p\rangle^{\mathrm{CCS}}
\langle n_q\rangle^{\mathrm{CCS}}.
\end{equation}
Let $\nu_{p,R}$ and $\Gamma_{pq,R}$ denote the occupation of mode $p$ and the connected covariance between modes $p$ and $q$, respectively, obtained from the coherent evolution of region $R$. Taking these quantities to be zero when their support is not contained in $R$, and following Eq.~\eqref{eq:union}, we have
\begin{align}
 \nu_p&=\sum_R a_R\nu_{p,R},\\
 \Gamma^{\mathrm{CCS}}_{pq}&=\sum_R a_R\Gamma_{pq,R},\qquad p\ne q .
 \label{eq:linkedcov}
\end{align}
where $\nu_p=\langle n_p\rangle^{\mathrm{CCS}}$. Hence, if two modes are sufficiently far apart that no coherent region contains both of them, we approximate their joint occupation by the product of their individual occupations. For the one-dimensional chain this is the case whenever the two sites are separated by at least $W$ lattice spacings. We use this construction for all distinct pairs of modes, whereas for $p=q$ we use the identity $n_p^2=n_p$.

Importantly, our construction preserves the expectation value of the total number of fermions of each spin species. To see this, let $N_\sigma(R)$ denote the number of fermions of spin $\sigma$ initially contained in region $R$. Since the particle number is conserved within each coherent subsystem, and each site is counted exactly once in the expansion of Eq.~\eqref{eq:union} when the coherent regions cover the lattice, we have
\begin{equation}
\sum_{p\in\sigma}\nu_p
=\sum_R a_R N_\sigma(R)
=N_\sigma(\Lambda),
\end{equation}
independently of the size of the coherent regions.

Let us now consider the second moments of the occupations. Defining $\overline{\Gamma}=\sum_R a_R\Gamma_R$, where $\Gamma_R$ is the full covariance matrix of region $R$ extended by zero outside the region, particle-number conservation within each subsystem implies that $\Gamma_Rv_\sigma=0$, where $v_\sigma$ is the indicator vector for the modes of spin $\sigma$. Thus, we also have $\overline{\Gamma}v_\sigma=0$. On the other hand, the identity $n_p^2=n_p$ fixes the diagonal elements of $\Gamma^{\mathrm{CCS}}$ to $\nu_p(1-\nu_p)$, such that
\begin{align}
 \Gamma^{\mathrm{CCS}}&=\overline{\Gamma}+\operatorname{diag}(\delta_p),\\
 \delta_p&=\nu_p(1-\nu_p)-\sum_R a_R\nu_{p,R}(1-\nu_{p,R}).
 \label{eq:constraints}
\end{align}
Hence, $(\Gamma^{\mathrm{CCS}}v_\sigma)_p=\delta_p(v_\sigma)_p$. While our construction preserves the mean particle number, the corresponding fluctuations need not vanish at finite order. Moreover, since the covariance matrix is obtained from a signed combination of subsystem predictions and a correction to its diagonal, it need not be positive semidefinite. We study these properties of the reconstructed covariances in Appendices~\ref{app:chainreadout} and~\ref{app:2dreadout}.

When studying the effect of incorporating additional bath sites into a fixed core, we use Eq.~\eqref{eq:mobius} to calculate the corrections to the expectation value of the observable itself. Thus, we have two ways of calculating quantities such as the double occupancy, either by combining their expectation values directly or by combining their connected and disconnected contributions separately. These two constructions provide distinct approximations at finite order and recover the same result in the full-system limit.

\section{Numerical validation on 32 modes}
\subsection{One-dimensional 32-mode circuits}
\label{sec:chain32}
We first construct a 16-site, 32-mode chain with the same gate convention and initial state as the 120-mode experiment. Direct double-precision evolution in the full spin-number sector provides an exact circuit reference through all 30 considered evolution times.

\begin{figure*}[t]
\centering{\includegraphics[width=.96\textwidth]{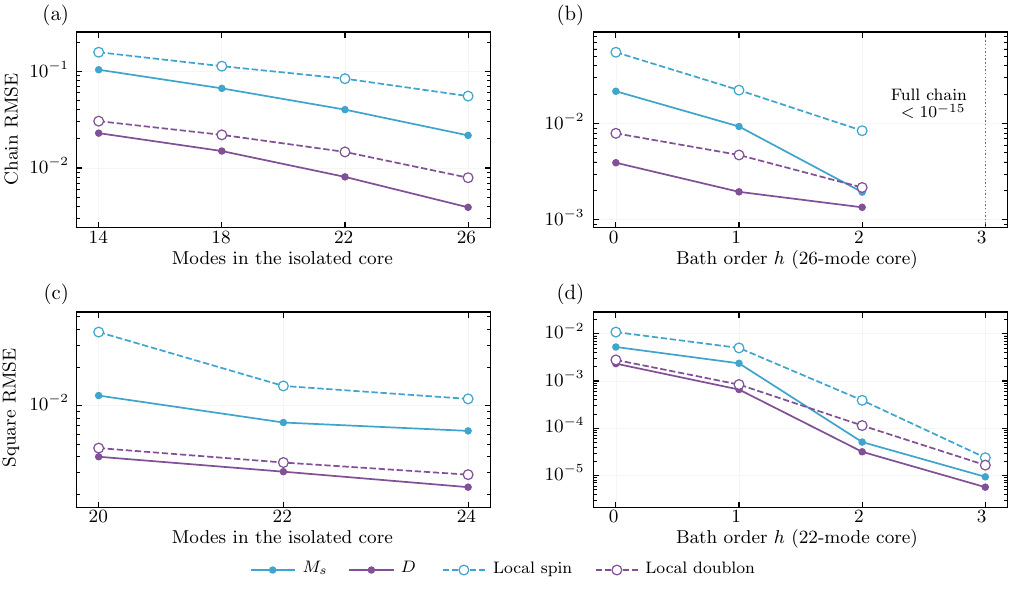}}
\caption{\textbf{Improving the accuracy of coherent-core simulations.}
We consider a 16-site chain and a $4\times4$ square lattice, both containing 32 fermionic modes, for which we can calculate the exact digitized dynamics.
(a),(c) RMSE in the staggered magnetization $M_s$, mean doublon density $D$, local spin densities and local double occupancies as a function of the size of the isolated coherent cores.
(b),(d) RMSE in the same quantities when keeping the coherent cores fixed and increasing the order $h$ to which we account for the influence of the bath.
The RMSEs are calculated over 30 nonzero evolution times for the chain, and over four and 20 nonzero evolution times for panels (c) and (d), respectively.
At third order in (b), we recover the full-chain result to numerical precision.}
\label{fig:shared}
\end{figure*}

We first assess the effect of increasing the size of an isolated coherent subsystem and then that of increasing the number of bath sites treated coherently while keeping the parent fixed. As shown in Fig.~\ref{fig:shared}(a), increasing the size of the coherent core reduces the root mean square error (RMSE) in both the spatial averages and the local observables. We obtain considerably more accurate predictions by combining the results of overlapping coherent intervals. In particular, for intervals of 14 sites, the RMSE in the staggered magnetization is already of the order of $10^{-4}$, while those of the local observables and the mean doublon density are of the order of $10^{-3}$. Increasing the interval width further reduces the RMSE of all four quantities, with the full-system result being recovered at $W=16$.

Next, rather than increasing the size of the parent core, we keep it fixed and account for the influence of the bath to different orders. For the one-dimensional chain, the spatial locality of the gates and the product structure of the initial state allow us to considerably reduce the number of subsystem calculations by considering only contiguous extensions of the parent interval (see Appendix~\ref{app:expansion}). As shown in Fig.~\ref{fig:shared}(b), starting from a parent core of 13 sites, we find that increasing the order of the bath corrections systematically reduces the RMSE of all four observables. In particular, the second-order corrections reduce the error in the staggered magnetization by more than an order of magnitude, while at third order we recover the full-system result. Thus, even without increasing the size of the parent core, we can substantially improve our predictions by accounting for its correlations with the bath.

\begin{figure*}[t]
{\includegraphics[width=.978\textwidth]{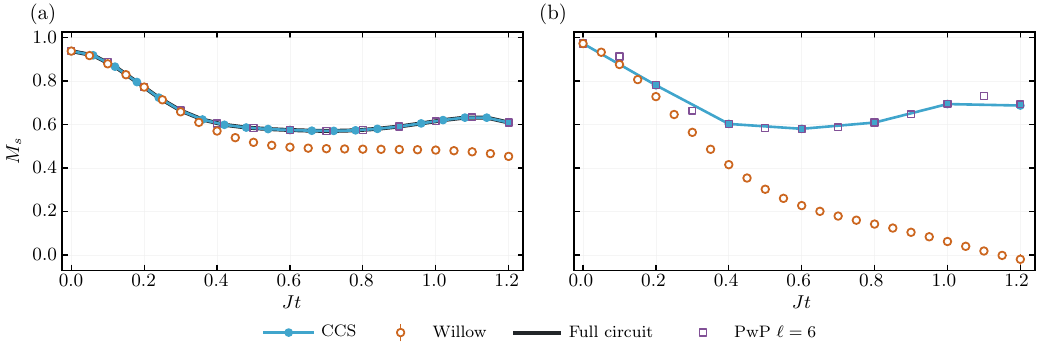}}
\caption{\textbf{Dynamics of the staggered magnetization on two-dimensional lattices.}
We compare the CCS predictions with the experimental results obtained on Google's Willow quantum processor and with the Patchwork Propagation (PwP) calculations with $\ell=6$ of Ref.~\cite{rudolph2026exploiting}.
(a) $4\times4$ lattice (32 fermionic modes), where we also show the results of the untruncated circuit simulation. The CCS predictions are obtained from 22-mode coherent cores with complete third-order bath corrections.
(b) $6\times6$ lattice (72 fermionic modes), where we use the family of overlapping coherent regions F3, containing at most 28 fermionic modes. We discuss additional contributions at $Jt=1.2$ in Appendix~\ref{app:supports}.
The experimental and PwP data are extracted from Ref.~\cite{rudolph2026exploiting}.}
\label{fig:published}
\end{figure*}
\subsection{Two-dimensional 32-mode circuits}
\label{sec:32}

We next consider the $4\times4$ lattice, for which we can also calculate the exact digitized dynamics by evolving the full system in the corresponding particle-number sector. As for the one-dimensional chain, we first study how the accuracy of our predictions changes upon increasing the size of the isolated coherent cores or accounting for the influence of the bath to different orders. As shown in Fig.~\ref{fig:shared}(c), increasing the size of the isolated cores reduces the RMSE of all four observables. Interestingly, we obtain considerably larger improvements by keeping the coherent cores fixed and accounting for their correlations with the bath. In particular, starting from coherent cores of eleven sites (22 fermionic modes), we find that including the third-order bath corrections reduces the RMSE of all four observables by two to three orders of magnitude (Fig.~\ref{fig:shared}(d)). Further details of these calculations, including the errors at individual evolution times and the effect of the numerical precision used to represent the coherent states, are given in Appendix~\ref{app:bath}. At third order, the RMSEs in the local spin densities and double occupancies are already of the order of $10^{-5}$.

Next, we compare the CCS predictions with those obtained using other simulation methods. Figure~\ref{fig:published}(a) shows the dynamics of the staggered magnetization obtained using CCS and PwP, together with the untruncated circuit simulation and the experimental results. For the CCS calculation we use the 22-mode cores and complete third-order bath corrections of Fig.~\ref{fig:shared}(d), obtaining predictions that are indistinguishable from the untruncated results on the scale of the figure. Over the 20 nonzero evolution times considered, the RMSE in $M_s$ is $9.42\times10^{-6}$. Restricting our comparison to the four nonzero evolution times common to our calculations and the published PwP results, we find that the CCS error is approximately seven times smaller than that of the most accurate PwP calculation ($\ell=6$).

Interestingly, while the staggered magnetization measured on Willow is in good agreement with the classical predictions at short evolution times, the two increasingly deviate as time progresses. In particular, whereas the experimentally measured magnetization continues to decrease, the ideal circuit dynamics exhibit an increase in $M_s$ after reaching a minimum near $Jt=0.7$. Both CCS and PwP reproduce this feature of the dynamics. As we will see below, a similar discrepancy between the classical simulations and the experimental results arises for the larger $6\times6$ lattice.

We next investigate the accuracy obtained by combining the predictions of overlapping coherent regions according to Eq.~\eqref{eq:union}. To this end, we construct different families of coherent regions by exploiting the geometry of the lattice. We start by considering all rectangular regions containing at most twelve sites (family F0). We then enrich this family by including regions obtained from $4\times4$ squares by removing four, three or two of their corners, giving families F1, F2 and F3, respectively. Finally, we consider rectangles containing at most fifteen sites together with $4\times4$ squares with one corner removed (family F4). In this way, we can account for correlations involving different spatial arrangements of the sites without necessarily increasing the maximum size of the coherent subsystems. The precise construction of these families is given in Appendix~\ref{app:expansion}.

\begin{table}[t]
\caption{\textbf{Accuracy and computational cost of different families of coherent regions.}
We calculate the staggered magnetization of the 32-mode circuit at $Jt=1.2$ using double precision. Here $q_{\max}$ denotes the maximum number of fermionic modes in a coherent subsystem. Errors are calculated relative to the untruncated circuit simulation. We report the total CPU time and peak resident memory per process. The 30-mode calculations use up to three concurrent workers, whose aggregate peak memory is not available.}
\label{tab:fp64}
\begin{ruledtabular}
\setlength{\tabcolsep}{3pt}
\begin{tabular}{lrrrr}
Method &$q_{\max}$& Abs. error & CPU (s)& MiB\\
F0 &24&$2.99\times10^{-4}$&0.95&196\\
F1 &24&$9.56\times10^{-5}$&1.05&199\\
F2 &26&$7.80\times10^{-6}$&3.24&267\\
F3 &28&$1.19\times10^{-5}$&15.25&452\\
F4 &30&$2.55\times10^{-7}$&70.36&1142\\
F4 + loops &30&$1.67\times10^{-7}$&70.55&1142\\
Full sector &32&0&71.95&2473\\
\end{tabular}
\end{ruledtabular}
\end{table}

Table~\ref{tab:fp64} shows the results obtained with these families at $Jt=1.2$ using double precision. Interestingly, while the largest coherent regions in F0 and F1 contain the same number of modes, the latter reduces the error in the staggered magnetization by a factor of approximately three. With family F2, containing coherent regions of at most 26 fermionic modes, we obtain an absolute error of $7.80\times10^{-6}$ while reducing the CPU time and peak process memory by factors of approximately 22 and nine, respectively, relative to the full-sector simulation. Including larger regions and additional perimeter contributions allows us to further reduce the error to $1.67\times10^{-7}$. However, we also see that increasing the maximum size of the coherent regions does not necessarily reduce the error, as evidenced by the results for F2 and F3. We will return to this point when studying the larger lattice. Further comparisons at earlier evolution times are given in Appendix~\ref{app:bath}.

Finally, using family F2, we calculate all one- and two-mode occupation correlators at eight nonzero evolution times. Comparing against the full-sector evolution in double precision, we obtain an RMSE of $1.08\times10^{-4}$ over all distinct joint occupations. Thus, a family of coherent regions containing at most 13 sites suffices to accurately reproduce not only the local observables but also the correlations between fermionic modes throughout the lattice.

\begin{figure*}[t]
\centering{\includegraphics[width=.75\textwidth]{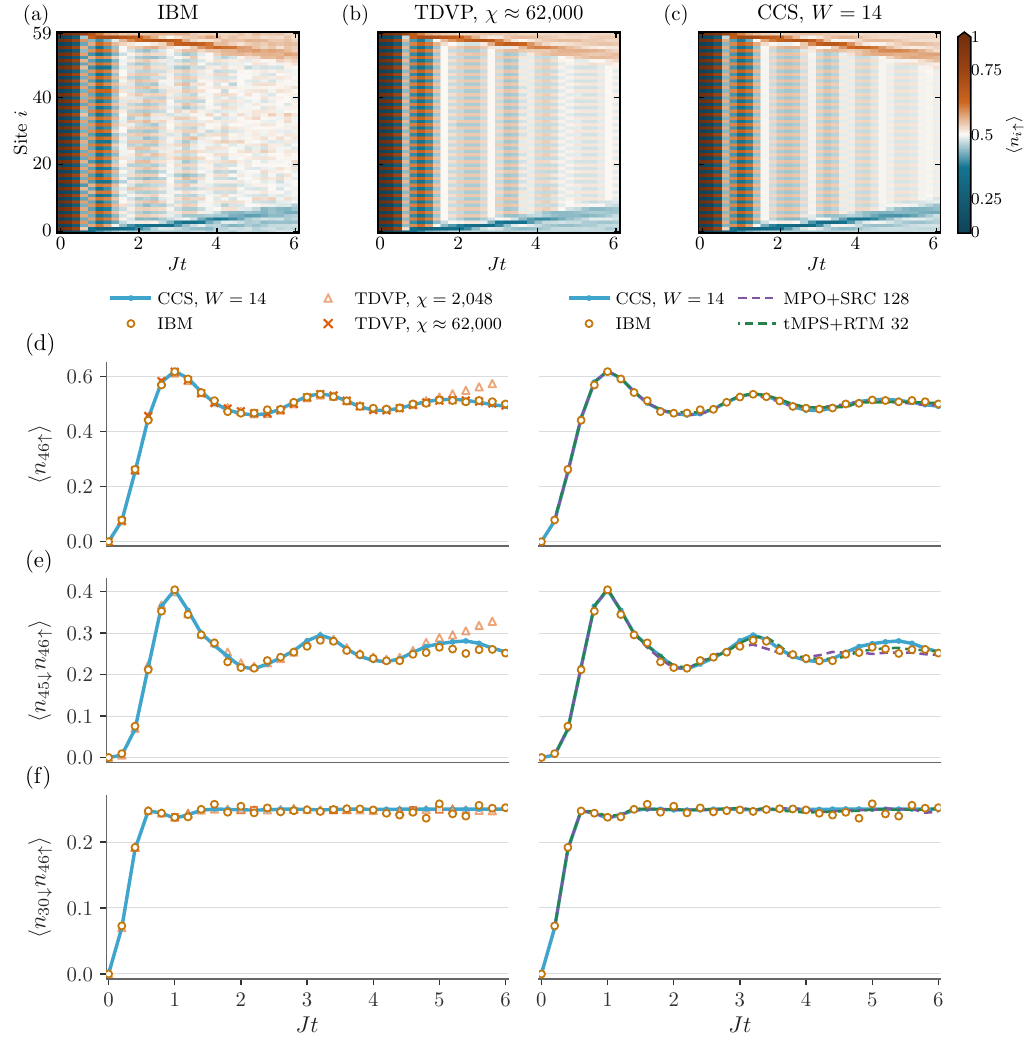}}
\caption{\textbf{Occupation dynamics of the 60-site chain.}
We consider the one-dimensional Fermi--Hubbard model with $U/J=-2$ initialized in an alternating spin configuration.
(a)--(c) Occupations of the spin-up fermionic modes throughout the chain as obtained experimentally~\cite{hartnett2026fast,tracker2026onedimensional}, with TDVP using a bond dimension of $\chi\approx62{,}000$~\cite{rausch2026pushing}, and with CCS using coherent intervals of width $W=14$, respectively. All three panels use the same color coding.
(d) Occupation of the spin-up mode at site 46.
(e),(f) Joint occupations of this mode with the spin-down modes at sites 45 and 30, respectively.
For each of (d)--(f), we compare CCS with TDVP in the left column and with matrix product operator propagation (MPO+SRC) and transverse tensor-network contraction (tMPS+RTM) from Ref.~\cite{ouyang2026fast} in the right column. Both columns show the same CCS and experimental results and use identical axis ranges for each observable.
The TDVP results with $\chi=2048$ are available up to $Jt=5.8$, whereas those with $\chi\approx62{,}000$ are available for (d) only.
The CCS calculations target the digitized dynamics implemented on the quantum processor, whereas the TDVP calculations target the continuous-Hamiltonian dynamics.}
\label{fig:hartnett-dynamics}
\end{figure*}

\section{Large-scale fermionic dynamics}
\label{sec:large}
\subsection{One-dimensional dynamics on 120 modes}
\label{sec:chain120}
We now turn to the 60-site chain, for which we calculate every one-mode occupation and every distinct two-mode joint occupation. This corresponds to 7260 observables at each of the 31 circuit depths. We use the interval expansion of Eq.~\eqref{eq:interval} together with the covariance reconstruction described above.

\begin{figure*}[t]
\centering{\includegraphics[width=.96\textwidth]{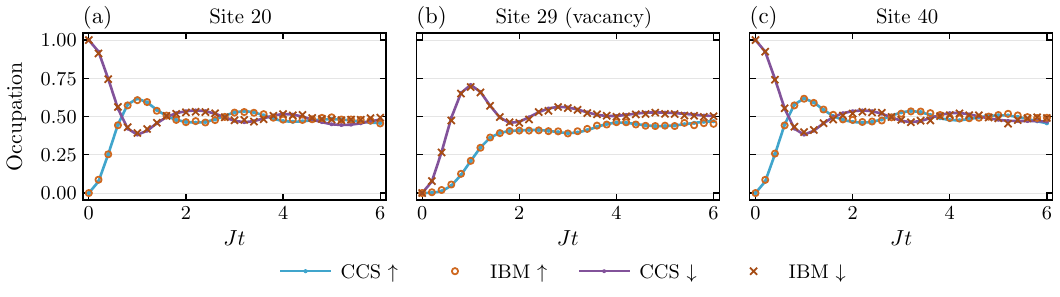}}
\caption{\textbf{Occupation dynamics of the 60-site chain with a vacancy.}
We consider the one-dimensional Fermi--Hubbard model with $U/J=-2$ initialized in an alternating spin configuration with the spin-up fermion at site 29 removed.
We compare the occupations of both spin species at sites 20 (a), 29 (b) and 40 (c) obtained with CCS using coherent intervals of width $W=14$ with the experimental results of Ref.~\cite{hartnett2026fast}.}
\label{fig:vacancy}
\end{figure*}

In Fig.~\ref{fig:hartnett-dynamics}(a)--(c) we compare the dynamics of the spin-up occupations throughout the lattice as obtained experimentally, with TDVP and with CCS. We find good agreement between the three sets of results, with CCS reproducing both the decay and subsequent oscillations of the initial alternating spin pattern, as well as the propagation of the effects of the open boundaries into the lattice. In the left column of Fig.~\ref{fig:hartnett-dynamics}(d)--(f), we compare the predictions of CCS and TDVP with the experimental results for three representative occupation correlators. In particular, for the occupation of the spin-up mode at site 46 (Fig.~\ref{fig:hartnett-dynamics}(d)), the CCS predictions remain in good agreement with the experiment and the $\chi\approx62{,}000$ TDVP calculation at later evolution times, whereas the predictions obtained with $\chi=2048$ begin to deviate from them. For the joint occupations of modes on neighboring and spatially separated sites (Fig.~\ref{fig:hartnett-dynamics}(e),(f)), we also find good agreement between CCS and the experimental results, although the $\chi=2048$ TDVP predictions exhibit appreciable late-time deviations for the neighboring modes.

Let us now assess the accuracy of our predictions across the entire lattice. To this end, we use the TDVP calculations with bond dimension $\chi=2048$, for which the complete set of occupation correlators is available. We restrict this comparison to evolution times up to $Jt=5.2$, before the discrepancies between TDVP calculations with different bond dimensions become particularly pronounced. We find that CCS yields smaller RMSEs than the experimental results for all four quantities considered above, with the errors in the mean and local double occupancies being approximately four and three times smaller, respectively. Moreover, when considering all 120 individual occupations and 7140 distinct joint occupations, we find that CCS reduces the RMSE relative to the experiment by approximately $32\%$ and $16\%$, respectively. Importantly, we note that here we are comparing the results of the digitized dynamics with those obtained by evolving the system under the continuous Hamiltonian.

We also investigate how the accuracy of the CCS predictions depends on the spatial separation between the fermionic modes. Interestingly, we find that the errors in the connected density covariances are largely concentrated around separations comparable to the width of the coherent intervals. In particular, for $W=14$, approximately $78\%$ of the total squared covariance error is associated with just 380 of the 7140 mode pairs. While the RMSE in the connected covariances is larger than that of the experiment, CCS yields smaller RMSEs in the joint occupations themselves. As we show in Appendix~\ref{app:chainreadout}, increasing the width of the coherent intervals shifts the largest contributions to the covariance error to increasingly distant pairs and reduces the overall covariance RMSE. These results illustrate how the spatial structure of the errors can guide the choice and refinement of the coherent regions.

Still, despite these small differences, the CCS and experimental predictions remain in good agreement throughout the evolution considered here. In particular, at the largest evolution time of $Jt=6$, the RMSE between the two sets of results is of the order of $10^{-2}$ for both the individual and joint occupations. 

A particularly relevant comparison is with the observable-based tensor-network calculations of Ref.~\cite{ouyang2026fast}, which rely on matrix product operator propagation and transverse tensor-network contraction. In the right column of Fig.~\ref{fig:hartnett-dynamics}(d)--(f), we compare their predictions with those of CCS and with the experimental results for the same three observables. To assess their accuracy quantitatively, we use the $\chi=4096$ TDVP calculations, not shown in Fig.~\ref{fig:hartnett-dynamics}, as a common reference over the evolution times up to $Jt=5.2$. We find that CCS yields smaller RMSEs for all three observables than the tensor-network calculations at the settings used for the computational resource comparison in Ref.~\cite{ouyang2026fast}. In particular, for the joint occupation of neighboring modes, the CCS RMSE is more than two times smaller than that obtained with matrix product operator propagation. A detailed comparison with the different tensor-network calculations is given in Appendix~\ref{app:ouyang}. Moreover, as we discuss in Sec.~\ref{sec:resources}, CCS achieves this accuracy at a substantially lower computational cost while simultaneously calculating all one- and two-mode occupation correlators.

Finally, we consider the dynamics of the 60-site chain initialized with a vacancy at site 29. While the presence of the vacancy breaks the translational equivalence of some of the coherent intervals, we can still exploit the equivalence of those with identical restricted initial states and evolution circuits to reduce the computational cost of CCS. As before, we use intervals of width $W=14$ to calculate all occupation correlators at the 31 evolution times. In Fig.~\ref{fig:vacancy} we compare the dynamics of the occupations of both spin species at three sites with the experimental results of Ref.~\cite{hartnett2026fast}, finding good agreement throughout the evolution, with an RMSE of approximately $10^{-2}$. The spatially resolved dynamics of the spin, holon and doublon densities obtained with CCS are shown in Appendix~\ref{app:vacancy}.

\subsection{Two-dimensional dynamics on 72 modes}
\label{sec:72}

\begin{figure}[t]
{\includegraphics[width=.978\columnwidth]{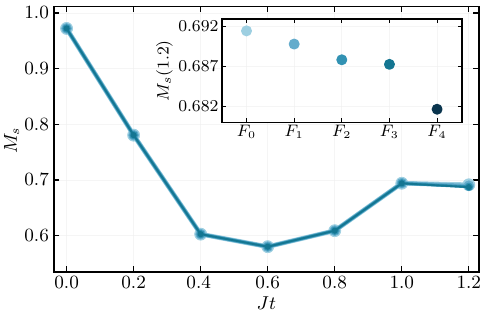}}
\caption{\textbf{Staggered magnetization of the $6\times6$ lattice.}
We show the dynamics obtained with the families of overlapping coherent regions F0--F3, which differ in the geometry and maximum size of their constituent regions.
The inset uses the same color scale and shows their predictions at the largest evolution time, together with that obtained using family F4.
We give the changes in $M_s(1.2)$ due to additional connected contributions in Appendix~\ref{app:supports}.}
\label{fig:trajectory}
\end{figure}

\begin{figure*}[t]
\centering
{\includegraphics[width=.96\textwidth]{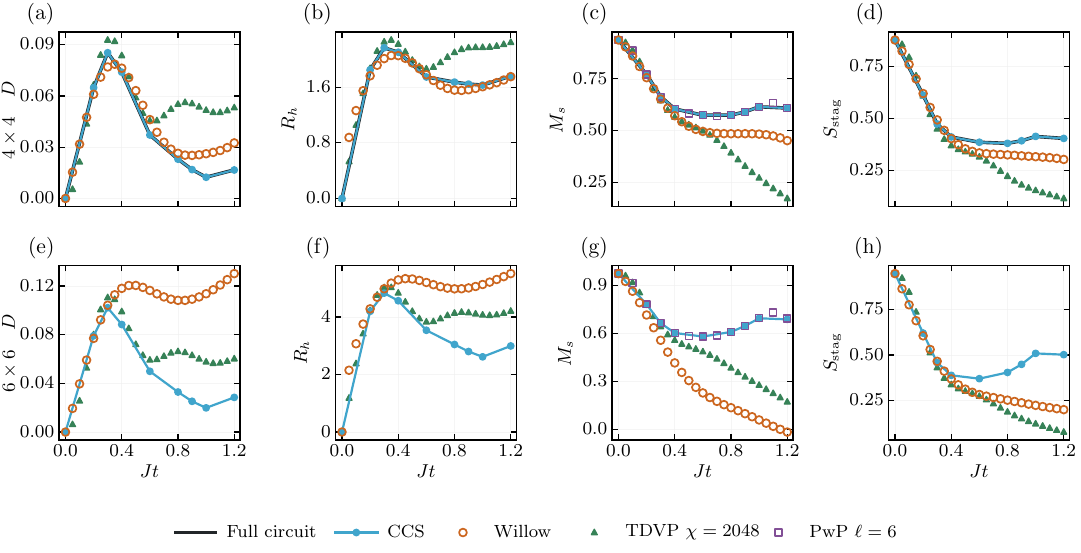}}
\caption{\textbf{Spin and charge dynamics of the two-dimensional Fermi--Hubbard model.}
We consider the $4\times4$ (top row) and $6\times6$ (bottom row) square lattices initialized in a N\'eel state with a vacancy, with $U/J=8$ and a flux of $\pi$ through each plaquette.
From left to right, we show the dynamics of the mean doublon density $D$, root-mean-square holon distance $R_h$, staggered magnetization $M_s$ and staggered spin second moment $S_{\rm stag}$.
The CCS predictions are obtained from the occupation correlators calculated using families F2 and F3 for the smaller and larger lattices, respectively.
We compare these predictions with the experimental results obtained on Willow and with the TDVP calculations with bond dimension $\chi=2048$ of Ref.~\cite{alam2025programmable,phasecraftdata}.
For the staggered magnetization we also show the PwP predictions with maximum patch size $\ell=6$~\cite{rudolph2026exploiting}.
For the $4\times4$ lattice we additionally show the untruncated circuit simulation.
While CCS and PwP target the digitized dynamics, TDVP targets the continuous-Hamiltonian dynamics.}
\label{fig:google_observables}
\end{figure*}

We next turn our attention to the $6\times6$ lattice, where evolving the full quantum state becomes computationally prohibitive. As for the smaller square lattice, we exploit the geometry of the system to construct the families of overlapping coherent regions F0--F4 and combine their predictions according to Eq.~\eqref{eq:union}.

In Fig.~\ref{fig:trajectory} we show the dynamics of the staggered magnetization obtained with the first four families. Interestingly, despite the different geometries and sizes of their constituent regions, the predictions of these families are virtually indistinguishable on the scale of the figure. Moreover, as shown in Fig.~\ref{fig:published}(b), the CCS predictions are in good agreement with those obtained using PwP~\cite{rudolph2026exploiting}. In particular, both methods predict an increase in the staggered magnetization after reaching a minimum near $Jt=0.6$, in contrast to the monotonic decay observed experimentally. Thus, we encounter a qualitative discrepancy between the classical simulations and the experiment similar to that observed for the $4\times4$ lattice.

We further investigate the dependence of the CCS predictions on the choice of coherent regions by considering the largest evolution time, $Jt=1.2$. As shown in the inset of Fig.~\ref{fig:trajectory}, the predictions for the staggered magnetization obtained with families F0--F4 differ by less than $0.01$. However, as discussed in Sec.~\ref{sec:32}, increasing the maximum size of the coherent regions does not necessarily account for all the relevant correlations involving fewer sites. In Appendix~\ref{app:supports} we use a closed-walk construction to identify spatial supports that are not contained in these families. Accounting for additional connected contributions involving eight and nine sites can modify the staggered magnetization by more than the differences between the predictions of families F0--F4. These results illustrate the importance of the geometry of the coherent regions when assessing the accuracy of the CCS predictions. Nevertheless, the late-time increase in the staggered magnetization is consistent with all the CCS calculations considered here.

Next, we investigate whether the discrepancies between the classical and quantum simulations extend to other observables. To this end, using family F3 we calculate all one- and two-mode occupation correlators of the 72-mode system, from which we obtain the dynamics of $D$, $R_h$, $M_s$ and $S_{\rm stag}$. In Fig.~\ref{fig:google_observables} we show these quantities for both square lattices and compare them with the experimental results and the TDVP calculations of Ref.~\cite{alam2025programmable,phasecraftdata}. For the staggered magnetization we also show the predictions obtained with PwP~\cite{rudolph2026exploiting}.

For the $4\times4$ lattice, the CCS predictions obtained with family F2 are indistinguishable from those of the untruncated circuit simulation on the scale of the figure. We obtain RMSEs of the order of $10^{-5}$ for $D$, $M_s$ and $S_{\rm stag}$, and of the order of $10^{-4}$ for $R_h$. Interestingly, while the experimental results for the holon distance are in good agreement with the ideal circuit dynamics, we observe appreciable discrepancies at later evolution times for the other three observables. In particular, both the staggered magnetization and spin second moment exhibit a recovery that is absent from the experimental results.

These discrepancies become considerably more pronounced for the $6\times6$ lattice. In addition to the recovery of the staggered magnetization, the CCS calculations predict a substantial increase in the staggered spin second moment at later evolution times, suggesting that the recovery of antiferromagnetic order extends beyond the local spin densities. Moreover, whereas the experimentally measured doublon density remains relatively large, the CCS predictions exhibit a considerable reduction after reaching a maximum near $Jt=0.3$. We also find a reduction in the spatial spread of the holons at later evolution times that is not reproduced experimentally. Thus, the discrepancy in the staggered magnetization is accompanied by substantial differences in both the spin and charge dynamics. We investigate the spatial distribution of these discrepancies in Sec.~\ref{sec:verification}.

\section{Computational resources}
\label{sec:resources}

The computational resources required by CCS depend on both the size and the number of coherent subsystems that we evolve. While the memory required to represent a coherent state is determined by the dimension of its particle-number sector, the computational time also depends on the number of distinct coherent evolutions. In particular, when different subsystems have equivalent initial states and restricted evolution circuits, their contributions can be obtained from a single coherent calculation. 

As we will see, exploiting these equivalences is particularly beneficial for the one-dimensional chain. Below we investigate the trade-off between accuracy and computational cost for both geometries and compare the resources required by CCS with those reported for previous classical and quantum simulations.

\subsection{One-dimensional chain}

\begin{figure*}[t]
\centering
{\includegraphics[width=.96\textwidth]{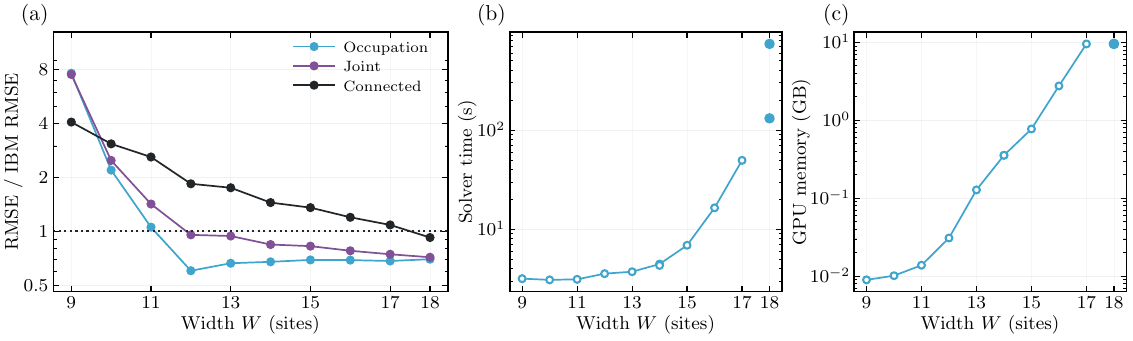}}
\caption{\textbf{Accuracy and computational cost of CCS as a function of the size of the coherent intervals.}
(a) Ratio of the RMSEs obtained with CCS and with the IBM quantum processor relative to the TDVP calculations with $\chi=2048$.
We consider all individual occupations, joint occupations and connected density covariances over the evolution times $Jt=0.2,\ldots,5.2$.
The horizontal dotted line indicates equal deviations from the reference.
(b),(c) Computational time of the solver and peak allocated GPU memory required to calculate all occupation correlators at the 31 evolution times.
The calculations are performed on a single laptop GPU using double precision, except for those at $W=18$ (filled circles in (b) and (c)), which use scaled half-precision storage.}
\label{fig:widthcost}
\end{figure*}

We first investigate how the accuracy and computational cost of CCS depend on the width of the coherent intervals. As shown in Fig.~\ref{fig:widthcost}(a), for intervals containing at least 12 sites, the RMSEs in both the individual and joint occupations are smaller than those of the experimental results relative to the TDVP reference. Interestingly, while increasing the width of the coherent intervals beyond 12 sites does not substantially improve the accuracy of the individual occupations, we observe a further reduction in the errors in the joint occupations and, in particular, in their connected contributions. For $W=18$, the RMSEs obtained with CCS are smaller than those of the experiment for all three classes of quantities. 

Naturally, these improvements in accuracy come at an increasing computational cost, as shown in Figs.~\ref{fig:widthcost}(b) and (c). In what follows, we focus primarily on the calculations with $W=14$, which provide a particularly favorable compromise between accuracy and computational cost (see Appendix~\ref{app:chainreadout}). In this case, we represent coherent subsystems containing at most 28 fermionic modes and exploit the equivalence of the restricted dynamics to calculate all 7260 occupation correlators at the 31 evolution times from just two coherent subsystem trajectories.

Two independent runs of these calculations on an NVIDIA RTX 3500 Ada Laptop GPU took between 4.97 and 6.56 seconds and required approximately $0.36$ GB of GPU memory. These times include the initialization of the calculation, the coherent evolutions, the calculation and combination of the occupation correlators, and the writing of the results. In comparison, the reported execution time on the IBM quantum processor is 166 seconds, or 265 seconds when including the additional characterization circuits~\cite{hartnett2026fast,ouyang2026fast}. Thus, CCS calculates the complete set of occupation correlators approximately 25--33 times faster than the execution of the quantum circuits.

For comparison, the original TDVP calculations of the dynamics of the 60-site chain were reported to take over 160 hours on 32 virtual CPU cores~\cite{hartnett2026fast,rausch2026pushing}. More recently, the authors of Ref.~\cite{rausch2026pushing} have reported calculations with bond dimensions of approximately 4880, 30,000 and 62,000, requiring 100 minutes, 4.1 hours and 5.35 hours, respectively. The first two calculations use one H200 GPU, whereas the latter uses four H200 GPUs. These calculations, however, target the evolution of the many-body state under the continuous Hamiltonian rather than the calculation of a specified set of observables of the digitized dynamics, and thus are naturally more expensive.

A more direct comparison can be made with the observable-oriented tensor-network simulations of Ref.~\cite{ouyang2026fast}. In particular, the authors report wall times of 9.85 hours and 54.3 minutes on a single H200 GPU to calculate the joint occupations using matrix product operator propagation and transverse tensor-network contraction, respectively. The corresponding calculations with CCS, which also include all individual occupations, are approximately 5400 and 490 times faster, respectively, even when using the longer of our two runtimes. Moreover, the authors estimate that by distributing their calculations over up to 120 H200 GPUs, these times could be reduced to 296 and 161 seconds, respectively. Even relative to these estimated runtimes, CCS on a single laptop GPU is approximately 45 and 25 times faster, respectively.

\begin{figure*}[t]
\centering
{\includegraphics[width=.96\textwidth]{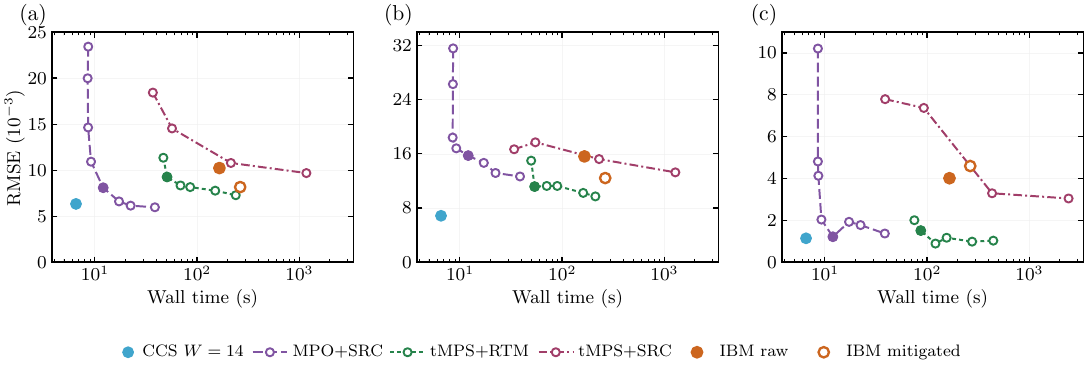}}
\caption{\textbf{Accuracy and computational time of different methods for simulating the dynamics of the 120-mode chain.}
We consider the individual occupation (a) and joint occupations (b),(c) shown in the right column of Fig.~\ref{fig:hartnett-dynamics}(d)--(f).
The RMSEs are calculated relative to the TDVP predictions with $\chi=4096$ over evolution times up to $Jt=5.2$, while the computational times correspond to the calculation of the trajectories up to $Jt=6$.
The tensor-network results are obtained from Ref.~\cite{ouyang2026fast}, filled circles indicating the settings used for their computational resource comparison.
Each tensor-network marker corresponds to the calculation of the observable shown in the corresponding panel on a single H200 GPU, whereas the CCS markers correspond to the calculation of all 7260 occupation correlators on a single laptop GPU.
For CCS the horizontal segment spans the runtimes of two independent calculations, with the circle indicating the longer runtime.
Open and filled orange circles show the IBM results with and without error mitigation, respectively.}
\label{fig:literature_cost}
\end{figure*}

In addition to comparing the computational cost of calculating the complete set of occupation correlators, in Fig.~\ref{fig:literature_cost} we compare the accuracy and runtime of the different methods for the three observables considered in the right column of Fig.~\ref{fig:hartnett-dynamics}(d)--(f). Interestingly, while each tensor-network calculation targets an individual observable, CCS calculates all occupation correlators in less time than any of the reported individual tensor-network calculations. Moreover, the accuracy of the CCS predictions is comparable to, and for the joint occupation of neighboring modes better than, that of the most accurate reported tensor-network calculations.

Finally, for the chain initialized with a vacancy, the number of distinct coherent subsystem calculations increases since some of the translational equivalences are lost. Nevertheless, the combined calculation of all occupation correlators for interval widths $W=12$ and $W=14$ takes approximately 14 seconds after initialization and requires approximately $0.36$ GB of GPU memory.

\subsection{Two-dimensional lattice}

\begin{figure}[t]
{\includegraphics[width=.978\columnwidth]{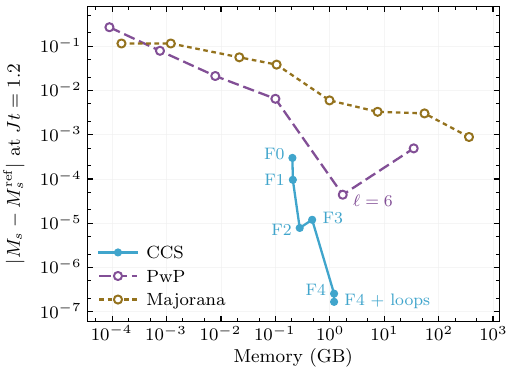}}
\caption{\textbf{Accuracy and memory requirements of different methods for simulating the 32-mode square lattice.}
We show the absolute error in the staggered magnetization at $Jt=1.2$ relative to the respective untruncated circuit simulations.
The results for Patchwork Propagation (PwP) and Majorana propagation are obtained from Ref.~\cite{rudolph2026exploiting}, while those for CCS correspond to the double-precision calculations of Table~\ref{tab:fp64}.
For CCS we report the peak resident memory per process, whereas for the operator-propagation methods we report the memory required to store their data structures.}
\label{fig:memory}
\end{figure}

\begin{table*}[t]
\caption{\textbf{Computational resources required to calculate all one- and two-mode occupation correlators.}
All calculations are performed in double precision on a single  Laptop GPU with an Intel Core i9-14900HX CPU.
The reported runtimes include initialization, the coherent subsystem evolutions, the calculation and combination of the occupation correlators, and the writing of the results.
For the square lattices we independently evolve each distinct coherent region at each nonzero evolution time, whereas for the chain each coherent evolution yields an entire trajectory.}
\label{tab:large_resources}
\begin{ruledtabular}
\begin{tabular}{lrrrr}
 & 120 modes & 32 modes & 72 modes & 32 modes\\
 & Chain, $W=14$ & Square, F2 & Square, F3 & Full square\\
\hline
Evolution times (including zero) &31&9&9&9\\
Occupation correlators per time &$7260$&$528$&$2628$&$528$\\
Maximum coherent modes &28&26&28&32\\
Distinct coherent subsystem representatives &2&21&223&1\\
Coherent subsystem evolutions &2&168&1784&8\\
Wall time (s) &4.97--6.56&6.38&98.70&22.64\\
Peak allocated GPU memory (GB) &0.356&0.128&0.356&3.588\\
Peak host memory (GB) &0.706&0.717&0.731&0.725\\
\end{tabular}
\end{ruledtabular}
\end{table*}

\begin{figure*}[t]
\centering
{\includegraphics[width=.96\textwidth]{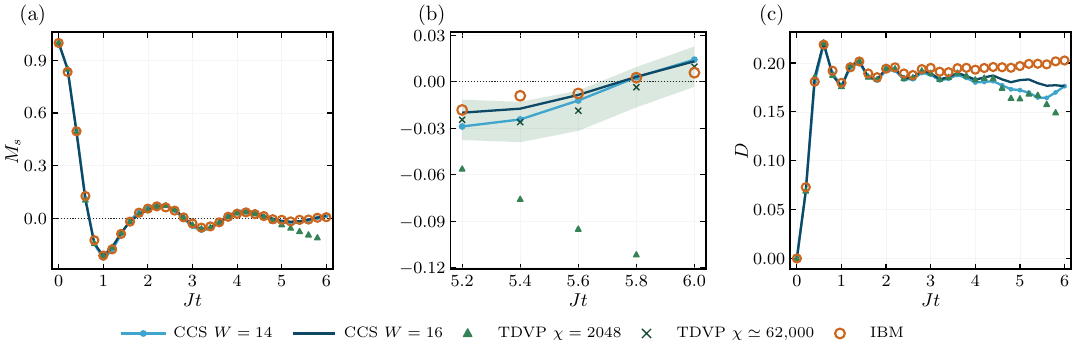}}
\caption{\textbf{Spin and charge dynamics of the 120-mode chain.}
(a) Dynamics of the staggered magnetization obtained experimentally and with CCS and TDVP.
(b) Enlargement of the dynamics at later evolution times, where we also show the predictions obtained with TDVP using a bond dimension of $\chi\approx62{,}000$.
The shaded region reflects the graphical resolution of the published TDVP density maps~\cite{rausch2026pushing} (Appendix~\ref{app:chainreadout}).
(c) Dynamics of the mean doublon density.
The CCS calculations with $W=14$ target the digitized dynamics, whereas those with $W=16$ use a smaller product-formula time step to approximate the continuous-Hamiltonian evolution.}
\label{fig:late}
\end{figure*}

We next compare the accuracy and memory requirements of CCS with those of the operator-propagation methods studied in Ref.~\cite{rudolph2026exploiting}. In Fig.~\ref{fig:memory} we show the absolute error in the staggered magnetization at $Jt=1.2$ for the $4\times4$ lattice as a function of the reported memory requirements of each method. Interestingly, using family F2 we obtain an error approximately six times smaller than that of the most accurate PwP calculation, while using approximately six times less reported memory. The differences are even more pronounced when comparing with Majorana propagation, relative to which we reduce the error by a factor of approximately 114 while using three orders of magnitude less reported memory. These results illustrate the advantage of retaining the coherent dynamics of selected spatial regions, rather than representing the evolved observable in terms of a large number of fermionic operators. 

Let us now consider the computational cost of calculating the complete set of occupation correlators. For the $4\times4$ lattice, using the same laptop GPU and numerical precision as for the one-dimensional chain, we find that the calculation with family F2 takes approximately 6.4 seconds and requires only $0.13$ GB of GPU memory. In comparison, the untruncated calculation of the same correlators on the same hardware requires approximately 22.6 seconds and $3.59$ GB of GPU memory. Thus, by combining the predictions of overlapping coherent regions, CCS reduces the computational time and GPU memory requirements by factors of approximately 3.5 and 28, respectively, while accurately reproducing the dynamics of the system.

For the $6\times6$ lattice, using family F3 we calculate all 2628 occupation correlators at nine evolution times in approximately 99 seconds, requiring only $0.36$ GB of allocated GPU memory. Interestingly, despite the considerable increase in the size of the lattice, the memory requirements remain the same as for the 120-mode chain, since the largest coherent subsystems in both calculations contain 28 fermionic modes. The larger computational time of the two-dimensional calculation is instead associated with the considerably larger number of distinct coherent regions that we need to evolve. For comparison, the TDVP calculations with $\chi=2048$ reported in Ref.~\cite{alam2025programmable} require approximately 6.5 days on four virtual CPU cores and 13 GB of RAM.  Table~\ref{tab:large_resources} summarizes the computational resources required by CCS for both geometries. Details of the numerical and resource comparisons are given in Appendix~\ref{app:circuits}.

\section{Assessing the predictions of quantum simulations}
\label{sec:verification}

One of the benefits of having several methods for classically simulating a quantum system is that they provide independent means of assessing the accuracy of quantum simulations. In particular, when different classical methods rely on fundamentally different representations of the dynamics, the correlations neglected in their calculations need not be the same. Thus, agreement between their predictions is of particular interest in regimes where we cannot obtain ideal reference values. This is illustrated by the dynamics of the staggered magnetization in the two experiments considered here.

Let us first consider the one-dimensional 120-mode chain. As shown in Fig.~\ref{fig:late}(a), CCS reproduces the decay and subsequent oscillations of the staggered magnetization observed experimentally. Interestingly, while at earlier evolution times the TDVP calculations with $\chi=2048$ also reproduce these oscillations, at later times they predict a decrease in the staggered magnetization that is absent from both the experiment and the CCS predictions. Instead, as shown in Fig.~\ref{fig:late}(b), the staggered magnetization increases between $Jt=5.2$ and $Jt=6$.

To further investigate this feature of the dynamics, we use the TDVP calculations with $\chi\approx62{,}000$ reported in Ref.~\cite{rausch2026pushing}. In particular, we exploit the symmetry of the Hamiltonian and the initial state under the combined action of a reflection about the center of the chain and an exchange of the two spin species to reconstruct the staggered magnetization from the spin-up occupations. We find that the larger-bond-dimension TDVP calculations also predict an increase in the staggered magnetization over this time interval. Moreover, to distinguish the effects of the digitization of the dynamics from those of the CCS approximation, we perform additional CCS calculations with $W=16$ and a smaller product-formula time step. As shown in Fig.~\ref{fig:late}(b), the predictions of these calculations are in good agreement with those obtained using the larger-bond-dimension TDVP calculation. Thus, two independent classical simulation methods support the late-time increase in the staggered magnetization observed experimentally.

\begin{figure*}[t]
\centering
{\includegraphics[width=.96\textwidth]{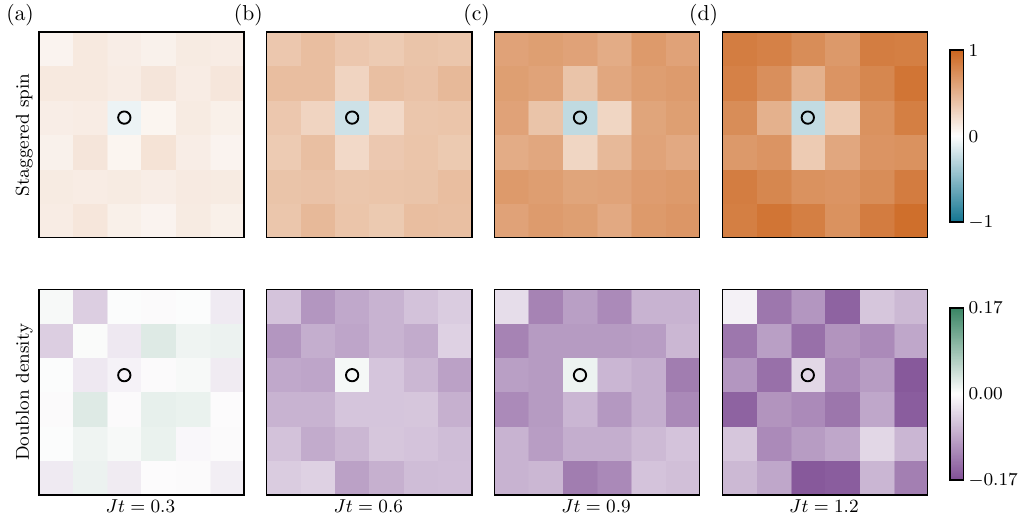}}
\caption{\textbf{Spatial distribution of the discrepancies between CCS and the quantum simulation of the 72-mode system.}
We show the differences between the CCS and experimental predictions for the local staggered spin densities $\eta_i m_i$ (top row) and the local double occupancies $d_i$ (bottom row) at four evolution times.
Positive (negative) values indicate that CCS predicts larger (smaller) expectation values than those measured experimentally.
Following Ref.~\cite{alam2025programmable}, we symmetrize the CCS predictions with respect to reflection about the diagonal of the lattice.
The circle indicates the position of the initial vacancy.}
\label{fig:residuals}
\end{figure*}

Then, the dynamics of the mean doublon density, shown in Fig.~\ref{fig:late}(c), provide a different picture. While at earlier evolution times the CCS predictions are in good agreement with the experiment, at later times both CCS and TDVP predict a reduction in the doublon density that is not reproduced experimentally. Hence, while the experimental recovery of the staggered magnetization is supported by our classical simulations, the late-time charge dynamics exhibit appreciable discrepancies.

The two-dimensional 72-mode circuit provides an interesting contrast. As we have seen in Figs.~\ref{fig:published} and \ref{fig:google_observables}, both CCS and PwP predict a late-time increase in the staggered magnetization that is absent from the measurements on Willow. Here the availability of the complete set of occupation correlators allows us to investigate the spatial distribution of the discrepancies between the classical and quantum simulations.

Next, in Fig.~\ref{fig:residuals} we show the differences between the local staggered spin densities and double occupancies obtained with CCS and those measured experimentally. Interestingly, while at earlier evolution times the two sets of predictions are in good agreement throughout the lattice, as time progresses we observe an increasingly large discrepancy on practically every site. In particular, at $Jt=1.2$ the local staggered spin density predicted by CCS is larger than that measured experimentally on all 35 initially occupied sites. Similarly, CCS predicts a smaller doublon density on every site of the lattice. Moreover, the spin correlations between neighboring sites exhibit stronger antiferromagnetic correlations in the CCS calculations on 56 of the 60 bonds (see Appendix~\ref{app:2dreadout}). While the discrepancies in the staggered spin densities are somewhat larger near the boundaries of the lattice, they are also appreciable throughout its interior. Thus, the discrepancy in the staggered magnetization cannot be attributed solely to the dynamics in the vicinity of the initial vacancy. Rather, the CCS predictions retain considerably more antiferromagnetic order throughout the lattice.

In interpreting these results, it is particularly important to distinguish between the dynamics of the digitized circuit and those generated by the continuous Hamiltonian. As we have seen in Fig.~\ref{fig:google_observables}, for the $4\times4$ lattice these two simulations already exhibit qualitatively different behavior. In particular, the late-time increase in the staggered magnetization is present in the untruncated circuit simulation but absent from the TDVP predictions. Thus, for the smaller lattice we can establish that this feature of the CCS predictions is not an artifact of the CCS approximation. While for the $6\times6$ lattice we no longer have access to the ideal circuit dynamics, the agreement between CCS and PwP provides further evidence that the recovery of the staggered magnetization is a feature of the digitized dynamics.

Taken together, the results for the two geometries illustrate how independent classical simulation methods can complement one another in assessing quantum simulations. For the one-dimensional chain, CCS and the larger-bond-dimension TDVP calculations support a feature of the experimentally observed dynamics that is missed by the original TDVP calculations. Conversely, for the two-dimensional lattice, the agreement between CCS and PwP calls into question whether the experimentally observed decay of the staggered magnetization accurately represents the dynamics of the digitized circuit.
\section{Discussion}

In the companion paper where we introduced CCS~\cite{bermejo2026coherent}, we discussed different ways of accounting for the influence of a bath on a coherent core. While in Ref.~\cite{bermejo2026coherentotoc} we resorted to a stochastic description of the environment to calculate out-of-time-order correlators, here we account for its influence by combining calculations on different coherent subsystems. This construction allows us to exploit both the geometry of the lattice and the conservation of particle number within each subsystem to calculate all one- and two-mode occupation correlators of systems containing up to 120 fermionic modes at a fraction of the computational cost of previous classical simulations.

An interesting observation from our results is that increasing the size of the coherent subsystems does not necessarily improve the accuracy of the predictions. In both geometries, the spatial arrangement of the sites whose joint dynamics we retain is particularly important when accounting for correlations. In this respect, an interesting direction for future work is to develop criteria for constructing coherent regions based on the structure of the interacting dynamics and the quantity of interest, rather than simply on the spatial extent of the regions.

Finally, our results illustrate how classical simulation methods relying on different representations of quantum dynamics can complement one another in assessing the accuracy of quantum simulations. While the agreement between two classical methods does not guarantee that their predictions reproduce the ideal dynamics, it can motivate further investigations into the discrepancies between classical and quantum simulations. We expect that the ability to tailor the computational resources of CCS to the quantity of interest will be particularly useful in assessing the accuracy of quantum simulations of increasingly large systems.

\section*{Acknowledgments}
M.C. acknowledges support by the Laboratory Directed Research and Development (LDRD) program of Los Alamos National Laboratory (LANL) under project number 20260043DR. This work was also supported by LANL's ASC Beyond Moore’s Law project.

\section*{Code availability}
Code can be made available upon reasonable request.

\section*{Use of Artificial Intelligence}
The authors acknowledge the use of codex with ChatGPT Astra 6.2 and 6.3 for numerical verification and code optimization. In addition ChatGPT was also used for an initial draft of the manuscript.
\clearpage

\bibliography{quantum}

\clearpage
\appendix
\twocolumngrid

\section{Evolution circuits and numerical implementation}
\label{app:circuits}

\subsection{Evolution circuits and reference data}
The one-dimensional system uses the mirrored product formula of Ref.~\cite{hartnett2026fast}, with $J\tau=0.2$ and 30 successive positive depths. The 16-site control uses the same circuit convention and initial state, with an untruncated FP64 reference in the sector with eight fermions of each spin species. For the 60-site chain, the public $\chi=2048$ TDVP archive contains all occupation correlators through $Jt=5.8$. The three published $\chi=4096$ trajectories extend to $Jt=5.2$, and selected higher-bond-dimension occupation data extend to $Jt=6$~\cite{hartnett2026fast,tracker2026onedimensional,rausch2026pushing}. These TDVP calculations target the continuous Hamiltonian.

For the square lattice, define the hopping rotation on bond $b=(i,j)$ by
\begin{equation}
 T_b(\theta)=\exp(i\theta s_{ij} H_b),\,\,
 H_b=\sum_\sigma(c^\dagger_{i\sigma}c_{j\sigma}                  +c^\dagger_{j\sigma}c_{i\sigma}).
 \label{eq:hop}
\end{equation}
Let $(b_1,\ldots,b_m)$ be the chronological bond sequence reconstructed from Appendix D.2 of Ref.~\cite{alam2025programmable}, tracking the orbital permutations in the swap network. At each target time $t$ we prepare the initial state and apply three symmetric steps with $\tau=t/3$. Each step consists of the hopping gates $T_{b_1}(J\tau/2),\ldots,T_{b_m}(J\tau/2)$, the on-site interaction evolution for time $\tau$, and the hopping gates in reverse order with the same angles. Thus, unlike the chain, each target time corresponds to an independent circuit. For the $4\times4$ lattice, we obtain the reference values by evolving the full state in the corresponding particle-number sector without truncation.

The Willow and PwP magnetization curves in Fig.~\ref{fig:published} are extracted from the vector graphics of Ref.~\cite{rudolph2026exploiting}. For Figs.~\ref{fig:google_observables} and \ref{fig:residuals}, we use the mitigated three-layer expectation-value tables of Ref.~\cite{phasecraftdata}. The archive orders the spin-up modes before the spin-down modes, with sites ordered by $yL+x$. We obtain the occupations from $(1-\langle Z_p\rangle)/2$ and distinct joint occupations from $(1-\langle Z_p\rangle-\langle Z_q\rangle+\langle Z_pZ_q\rangle)/4$. 

\subsection{Particle-number sector calculations}

We represent the state of each coherent subsystem as a matrix indexed by the occupation strings of the two spin species. Hopping gates act on pairs of rows or columns, accounting for the hopping sign $s_{ij}$ and the fermionic parity, while interaction gates introduce occupation-dependent phases.

We perform calculations using single and double precision (FP32 and FP64). We also consider a compressed representation (INT12) in which the real and imaginary parts of the amplitudes are stored as signed twelve-bit integers with a common scale for blocks of 32 or 256 complex amplitudes. For the chain, all calculations use double precision except those with $W=18$, which use scaled half-precision amplitude storage.
\subsection{Error metrics and computational resources}

Unless otherwise stated, the RMSEs are calculated over all nonzero evolution times and all observables of a given type. For the comparisons against the full TDVP data of the 60-site chain, we consider the 26 evolution times up to $Jt=5.2$. For the double-precision calculations of the square-lattice occupation correlators, we use $Jt=0,0.2,0.3,0.4,0.6,0.8,0.9,1.0,1.2$.

In Table~\ref{tab:fp64} we report the total CPU time and peak memory per process, whereas in Table~\ref{tab:large_resources} we report the wall time and peak GPU and host memory. The latter calculations are performed on a single NVIDIA RTX 3500 Ada Laptop GPU.

For the comparison in Fig.~\ref{fig:memory}, we extract the errors and memory requirements from Fig.~11(b) of Ref.~\cite{rudolph2026exploiting}. Note that the authors report the memory required to store their data structures rather than the peak process memory, and calculate the errors relative to their own circuit reference. Similarly, for the runtime comparisons we use the computational resources reported in Ref.~\cite{ouyang2026fast}, distinguishing between measured runtimes and estimates for parallel executions.

\section{Combining and selecting coherent regions}
\label{app:expansion}

\subsection{Relation between the expansions}
The sum of the fixed-core corrections of Eq.~\eqref{eq:mobius} over all $A\subseteq B$ is
\begin{align}
 \sum_{A\subseteq B}\Delta_A F_i(C)
 &=\sum_{R\subseteq B}F_i(C\cup R)\sum_{R\subseteq A\subseteq B}(-1)^{|A|-|R|}\nonumber\\
 &=F_i(\Lambda).
\end{align}
Similarly, M\"obius inversion of Eq.~\eqref{eq:weight} gives $F(S)=\sum_{R\subseteq S}W(R)$. Substituting this identity into Eq.~\eqref{eq:mobius}, the coefficient of $W_i(Q)$ is
\begin{equation}
 \sum_{Q\setminus C\subseteq R\subseteq A}(-1)^{|A|-|R|}
 =\delta_{Q\setminus C,A},
\end{equation}
for $Q\subseteq C\cup A$. This gives Eq.~\eqref{eq:bath_linked}.

For overlapping regions, exchanging the sums in Eq.~\eqref{eq:union} gives
\begin{equation}
 a_R=\sum_{\substack{S\in\mathcal K\\R\subseteq S}}(-1)^{|S|-|R|}.
 \label{eq:coeffs}
\end{equation}
Equivalently, one adds the contributions of the maximal regions, subtracts their pairwise intersections, adds their triple intersections, and so on. A weight $W(S)$ is counted once if its support is contained in at least one maximal region and zero otherwise. In the implementation, equal intersections are collected before evolving the resulting regions.

\subsection{Spatial supports of the real-time expansion}
Consider a digitized evolution $U=u_M\cdots u_1$, resolving each on-site interaction layer into its individual site gates. Write $u_j=I+K_j$. Expanding both branches of $U^\dagger O_iU$ gives terms of the form
\begin{equation}
 A_{P,Q}=\langle\psi_0|K_P^\dagger O_i K_Q|\psi_0\rangle,
\end{equation}
where $P,Q\subseteq\{1,\ldots,M\}$ and $K_P$ denotes the chronologically ordered product of the selected $K_j$. Define
\begin{equation}
 S_{P,Q}=\operatorname{supp}(O_i)\cup
 \bigcup_{j\in P\cup Q}\operatorname{supp}(K_j).
\end{equation}
The restricted circuit keeps precisely the gates supported within the region $R$. For the product initial state, with $F_i(R)=0$ when $i\notin R$, we therefore have
\begin{equation}
 F_i(R)=\sum_{P,Q:\,S_{P,Q}\subseteq R}A_{P,Q}.
\end{equation}
Inserting occupation-basis resolutions of the identity gives the corresponding discrete real-time path sum. Applying Eq.~\eqref{eq:weight} to the gate expansion gives
\begin{equation}
 W_i(S)=\sum_{P,Q:\,S_{P,Q}=S}A_{P,Q}.
\end{equation}
Similarly, Eq.~\eqref{eq:bath_linked} gives
\begin{equation}
 \Delta_A F_i(C)=\sum_{P,Q:\,S_{P,Q}\setminus C=A}A_{P,Q}.
\end{equation}
Thus, rather than truncating the dynamical expansion at a given order in the interactions, our construction retains contributions according to their spatial supports. In particular, we account for the interactions to all orders within the retained supports.

\subsection{Interval expansions in one dimension}
For an observable consisting of single-site terms, if $S$ has disconnected components $S_1,S_2$, the product preparation and restricted even fermionic gates give $F(R)=F(R\cap S_1)+F(R\cap S_2)$ for $R\subseteq S$. Substituting in Eq.~\eqref{eq:weight}, each term contains a factor $\sum_{R_j\subseteq S_j}(-1)^{|S_j|-|R_j|}=0$ from the other component. Hence $W(S)=0$. The same conclusion holds for connected covariances: modes in different components have zero covariance, and if they lie in the same component the covariance is independent of all other components.

On the nearest-neighbor chain the connected subsets are intervals. Taking the mixed difference with respect to their endpoints gives Eq.~\eqref{eq:interval}. Summing over all intervals of width at most $W$ gives
\begin{align}
 F^{(W)}={}&\sum_{a=0}^{L-W}F([a,a+W-1])-\sum_{a=1}^{L-W}F([a,a+W-2]).
\end{align}
The second sum is empty for $W=L$, leaving the exact full-chain result. For fixed-core bath corrections we center the core on the measured site and shift it intact at a physical boundary. Factorization means that only contiguous left and right extensions of the core can contribute. The mixed differences are summed over extensions whose total length is at most $h$.

For the chain without a vacancy, the translational equivalence of the restricted circuits, up to an exchange of the spin species, allows us to perform a single coherent evolution for each interval width. In the presence of a vacancy, we can still exploit this equivalence between intervals with identical restricted initial states and gate sequences.
\subsection{Region selection in two dimensions}

For the fixed-core calculations on the $4\times4$ lattice, we partition the lattice into four disjoint $2\times2$ tiles. Each coherent core consists of its tile and the nearest sites in Manhattan distance, resolving ties according to the sum of distances to the four tile sites and then by site index. We account for the influence of the bath by including all subsets of up to $h$ sites.

For the overlapping-region construction, we consider all placements and orientations of the regions defining families F0--F4. For the double-precision validation on the $4\times4$ lattice, we restrict the families constructed on the $6\times6$ lattice to its central $4\times4$ square.

When identifying equivalent coherent regions, we account for their geometry, initial occupations and ordering of the hopping gates, up to permutations of commuting gates.
\section{Bath corrections and numerical precision on 32 modes}
\label{app:bath}

\begin{figure*}[t]
\centering
\includegraphics[width=.96\textwidth]{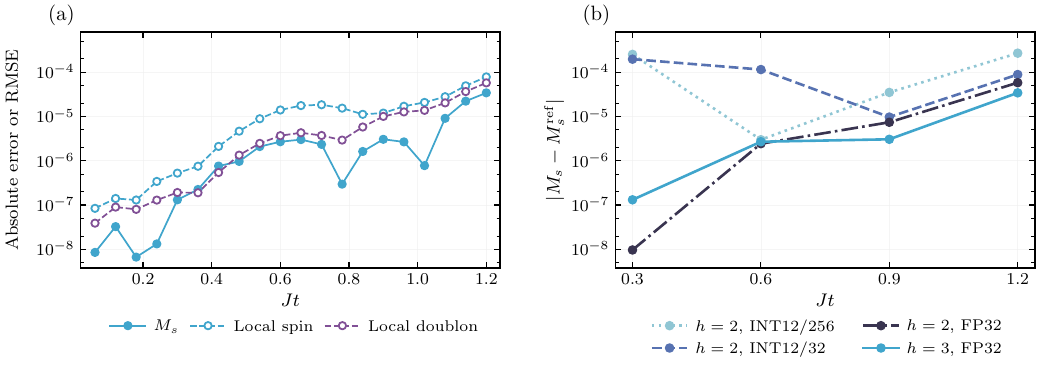}
\caption{\textbf{Accuracy of the bath corrections on the $4\times4$ lattice.}
(a) Errors in the spatial averages and local observables at individual evolution times for 22-mode coherent cores with third-order bath corrections.
(b) Absolute error in the staggered magnetization at the four evolution times common to CCS and PwP. We use 24-mode cores for $h=2$ and 22-mode cores for $h=3$.}
In both panels we use the untruncated FP32 circuit simulation as the reference.
\label{fig:dense}
\end{figure*}

In Fig.~\ref{fig:dense}(a) we show the errors in the spatial averages and local observables at individual evolution times for the $4\times4$ lattice. Here we consider the eleven-site coherent cores with third-order bath corrections of Fig.~\ref{fig:shared}(d). We find that the errors remain small throughout the evolution, both for the spatial averages and for the local observables.

We also investigate to what extent we can reduce the memory requirements of CCS by reducing the precision with which we represent the coherent states. As shown in Fig.~\ref{fig:dense}(b), for the $24+\mathrm{H}2$ calculations, using the INT12 representation reduces the memory required to store the coherent states by a factor of approximately 2.6 relative to FP32, at the expense of increasing the RMSE in the staggered magnetization from $2.91\times10^{-5}$ to approximately $10^{-4}$. Interestingly, we can partially recover this accuracy by reducing the number of amplitudes sharing a common scale from 256 to 32, with little increase in memory. For the third-order bath corrections we use FP32, since the combination of signed contributions can amplify errors in the individual coherent calculations.

Finally, in addition to the double-precision calculations at $Jt=1.2$ reported in Table~\ref{tab:fp64}, we assess the accuracy of family F2 at earlier evolution times. Over the four evolution times $Jt=0.4,0.8,1.0,1.2$, we obtain an RMSE in the staggered magnetization of $1.04\times10^{-5}$.

\section{Additional spatial supports on the 72-mode lattice}
\label{app:supports}

To identify spatial supports that are not contained in families F0--F4, we consider the expansion of the hopping rotations in powers of their generators. In the noninteracting limit, the contributions to the occupation of a given mode can be associated with closed walks on the lattice. Each such contribution enters the expansion of Eq.~\eqref{eq:weight} through the weight associated with the set of sites visited by the walk. While the interacting dynamics need not admit a description in terms of single-particle closed walks, we use this construction to identify additional spatial supports.

Specifically, we enumerate the supports of closed walks of up to fourteen hops. Starting from family F4, we first incorporate the missing rectangular perimeter supports, obtaining $M_s=0.68183$ at $Jt=1.2$. We then include the missing eight- and nine-site supports identified by this enumeration, obtaining $M_s=0.69517$ and $M_s=0.67113$, respectively. Interestingly, despite involving considerably fewer sites than the largest coherent regions in F4, these additional contributions have an appreciable effect on the staggered magnetization. These results illustrate the importance of selecting the geometry of the coherent regions independently of their size.

\begin{figure*}[t]
\centering
\includegraphics[width=.90\textwidth]{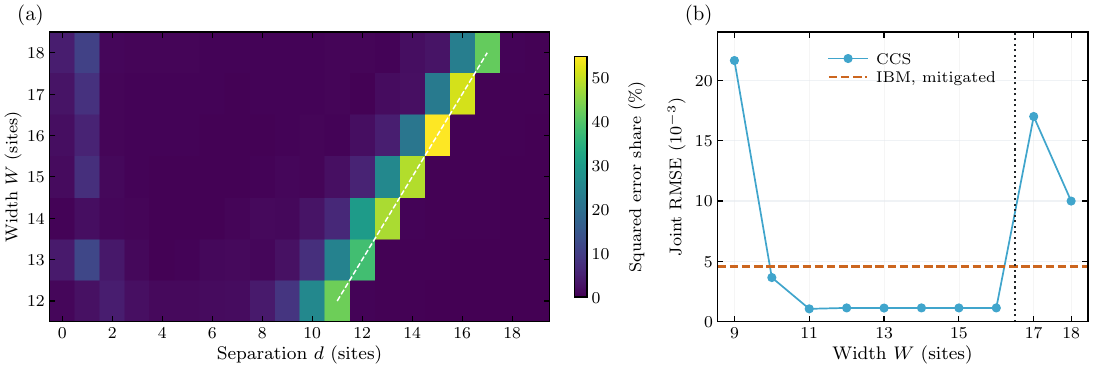}
\caption{\textbf{Accuracy of the occupation correlators as a function of the spatial separation and coherent interval width.}
(a) Fraction of the total squared covariance error associated with each spatial separation $d$ for different interval widths $W$.
The dashed lines indicate the largest separation contained within a coherent interval.
(b) RMSE in the joint occupation of the spin-down mode at site 30 and the spin-up mode at site 46 as a function of $W$.
The vertical line separates the widths for which the joint occupation is approximated by the product of the individual occupations from those for which we also account for their connected covariance.
We use the TDVP calculations with $\chi=2048$ and $\chi=4096$ as references in (a) and (b), respectively, over the 26 nonzero evolution times up to $Jt=5.2$.
The calculations with $W=18$ use scaled half-precision amplitude storage.}
\label{fig:separation}
\end{figure*}

\section{Occupation correlators on the 120-mode chain}
\label{app:chainreadout}

\subsection{Accuracy and interval width}

In Table~\ref{tab:chainerrors} we compare the CCS and experimental predictions for the different observables considered in the main text. We use TDVP calculations with $\chi=2048$ as our reference and consider evolution times up to $Jt=5.2$.

\begin{table}[t]
\caption{\textbf{Accuracy of the occupation correlators on the 60-site chain.}
RMSEs relative to the TDVP calculations with $\chi=2048$ over the 26 nonzero evolution times up to $Jt=5.2$.}
\label{tab:chainerrors}
\begin{ruledtabular}
\begin{tabular}{lrr}
Quantity & CCS ($W=14$) & IBM\\
$M_s$ &0.010802&0.012666\\
Local spin &0.013057&0.018957\\
$D$ &0.003234&0.012756\\
Local doublon &0.004863&0.014789\\
Individual occupations &0.007200&0.010658\\
Joint occupations &0.006821&0.008083\\
Connected covariances &0.004957&0.003424\\
\end{tabular}
\end{ruledtabular}
\end{table}

As discussed in the main text, the accuracy of the connected density covariances depends on the spatial separation between the fermionic modes. In Fig.~\ref{fig:separation}(a) we show the fraction of the total squared covariance error associated with each separation $d$. Interestingly, for the different interval widths considered, most of the error arises from pairs of modes separated by $W-2$ or $W-1$ sites. Note that for $d=W-1$ there is only one coherent interval containing both sites, which lie at opposite ends of the interval. While we account for the correlations generated between these sites within the interval, we neglect their interactions with the sites immediately outside it.

This also helps us understand why increasing the width of the coherent intervals can reduce the accuracy of individual joint occupations. Consider the spin-down mode at site 30 and the spin-up mode at site 46 in Fig.~\ref{fig:separation}(b). For $W=16$, approximating their joint occupation by the product of their individual occupations already yields an RMSE of approximately $10^{-3}$. Increasing the interval width by one site allows us to account for their connected covariance but increases the RMSE by more than an order of magnitude. Increasing the width further reduces the error. Thus, including the correlations between two sites without sufficiently accounting for the influence of their environment can yield less accurate predictions than neglecting these correlations altogether.

Finally, we recall that our goal is to approximate the occupation correlators rather than to construct a representation of the many-body quantum state. While for $W=14$ all individual pairs satisfy the Fr\'echet bounds to numerical precision, their reconstructed covariance matrix need not be positive semidefinite or satisfy the second-moment particle-number constraints discussed in Sec.~\ref{sec:density}. In particular, over the evolution considered here, its smallest eigenvalue can become negative. Nevertheless, as evidenced by the results in Table~\ref{tab:chainerrors}, we obtain accurate predictions without explicitly enforcing these constraints.

\begin{table*}[t]
\caption{\textbf{Accuracy of observable-based simulations of the 60-site chain.}
RMSEs relative to the TDVP calculations with $\chi=4096$ over the 26 nonzero evolution times up to $Jt=5.2$.
The tensor-network results are extracted from Fig.~3 of Ref.~\cite{ouyang2026fast}.
The last row gives the smallest reported tensor-network RMSE for each observable.}
\label{tab:ouyang_errors}
\begin{ruledtabular}
\begin{tabular}{lrrr}
Method & $\langle n_{46\uparrow}\rangle$ & $\langle n_{45\downarrow}n_{46\uparrow}\rangle$ & $\langle n_{30\downarrow}n_{46\uparrow}\rangle$\\
CCS ($W=14$)&0.006328&0.006855&0.001141\\
IBM (mitigated)&0.00812&0.01230&0.00457\\
MPO+SRC (128)&0.008087&0.015748&0.001215\\
tMPS+RTM (32)&0.009255&0.011168&0.001509\\
Best reported tensor-network setting&0.005963&0.009720&0.000889\\
\end{tabular}
\end{ruledtabular}
\end{table*}

\subsection{Late-time magnetization}

To obtain the staggered magnetization from the spin-up occupations reported in Ref.~\cite{rausch2026pushing}, we exploit the fact that both the Hamiltonian and the initial state are invariant under the combined action of a reflection about the center of the chain and an exchange of the two spin species. Hence, for the continuous-Hamiltonian dynamics we have
\begin{equation}
\langle n_{i\downarrow}\rangle_t
=\langle n_{L-1-i,\uparrow}\rangle_t,
\end{equation}
which allows us to calculate $M_s$ from the spin-up occupations alone.

The shaded region in Fig.~\ref{fig:late}(b) accounts for the finite color resolution of the published occupation maps, which introduces an uncertainty of approximately $0.0065$ in the individual occupations. Between $Jt=5.2$ and $Jt=6$, the larger-bond-dimension TDVP calculations yield an increase in the staggered magnetization of approximately $0.034$, with values compatible with the color resolution ranging from $0.008$ to $0.060$. For comparison, the increases obtained with CCS for the digitized and continuous-Hamiltonian dynamics are approximately $0.043$ and $0.033$, respectively, while that observed experimentally is approximately $0.024$. Thus, even within the graphical resolution of the published data, we can establish that the larger-bond-dimension TDVP calculations reproduce the late-time increase in the staggered magnetization.
\section{Occupation correlators on the square lattices}
\label{app:2dreadout}

For both square lattices, the families of coherent regions used in our calculations contain every site and every nearest-neighbor bond. However, there are eight pairs of modes on the $4\times4$ lattice and 408 pairs on the $6\times6$ lattice for which no coherent region contains both modes. For these pairs, we approximate their joint occupations by the product of their individual occupations. Note that we use the same set of occupation correlators to calculate all the observables considered in the main text. As for the one-dimensional chain, we obtain the occupation correlators directly from Eq.~\eqref{eq:linkedcov}, without imposing additional constraints on the reconstructed covariance matrices.

\begin{figure*}[t]
\centering
\includegraphics[width=.88\textwidth]{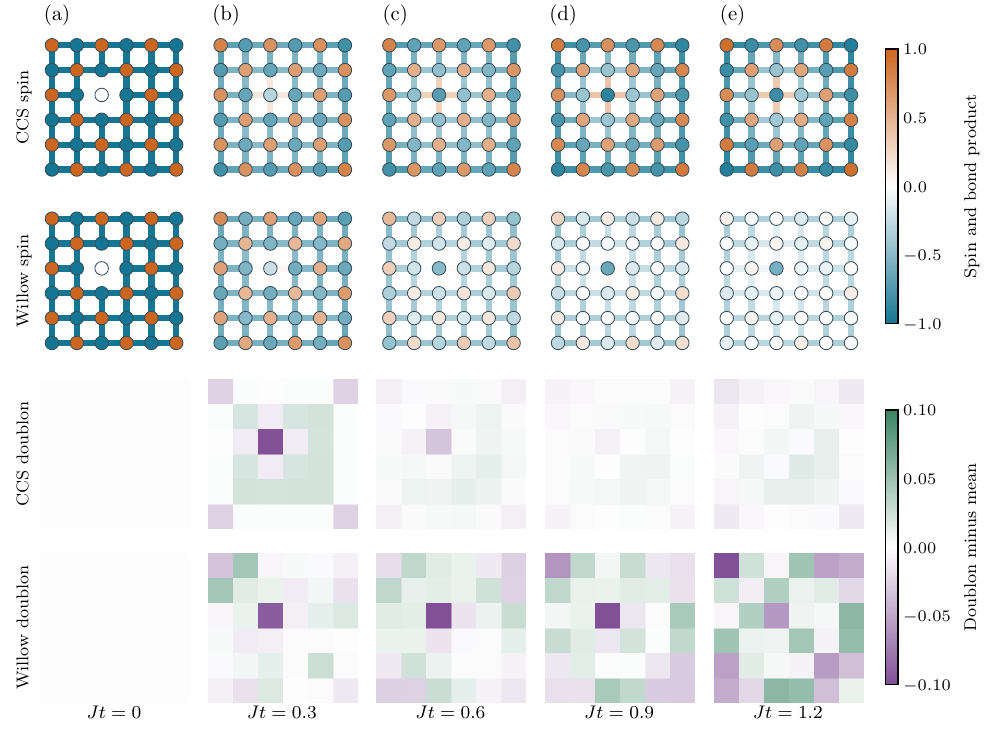}
\caption{\textbf{Spatially resolved spin and charge dynamics of the $6\times6$ lattice.}
We compare the local spin densities, nearest-neighbor spin products and deviations of the local double occupancies from their spatial average, $d_i-D$, obtained with CCS using family F3 and measured on Willow.
For each quantity we use the same color scale for both sets of results.
The CCS predictions are symmetrized under reflection about the diagonal of the lattice.}
\label{fig:maps72}
\end{figure*}

In Fig.~\ref{fig:maps72} we compare the spatially resolved spin densities, nearest-neighbor spin products and double occupancies obtained with CCS and measured on Willow. Following Ref.~\cite{alam2025programmable}, we average the CCS predictions with their images under reflection about the diagonal of the lattice. As discussed in the main text, at later evolution times the CCS predictions retain considerably more antiferromagnetic order than the experimental results. While the differences in the local staggered spin densities are larger at the boundaries than in the interior of the lattice, the differences in the double occupancies are comparable in both regions. Moreover, at $Jt=1.2$, the spin products predicted by CCS are more negative than those measured experimentally on 56 of the 60 nearest-neighbor bonds.

\section{Comparison with observable-based tensor-network simulations}
\label{app:ouyang}

In Table~\ref{tab:ouyang_errors} we compare the accuracy of CCS with that of the observable-based tensor-network simulations of Ref.~\cite{ouyang2026fast} for the three observables shown in the right column of Fig.~\ref{fig:hartnett-dynamics}(d)--(f). We report the errors both for the settings used in the computational resource comparison of Ref.~\cite{ouyang2026fast} and for those yielding the smallest error for each observable. In the latter case, CCS yields a smaller error for the joint occupation of neighboring modes and comparable errors for the other two observables. Note that these comparisons are restricted to the three occupation correlators reported in Ref.~\cite{ouyang2026fast}.

\section{Additional results for the chain with a vacancy}
\label{app:vacancy}

\begin{figure*}[t]
\centering
\includegraphics[width=.96\textwidth]{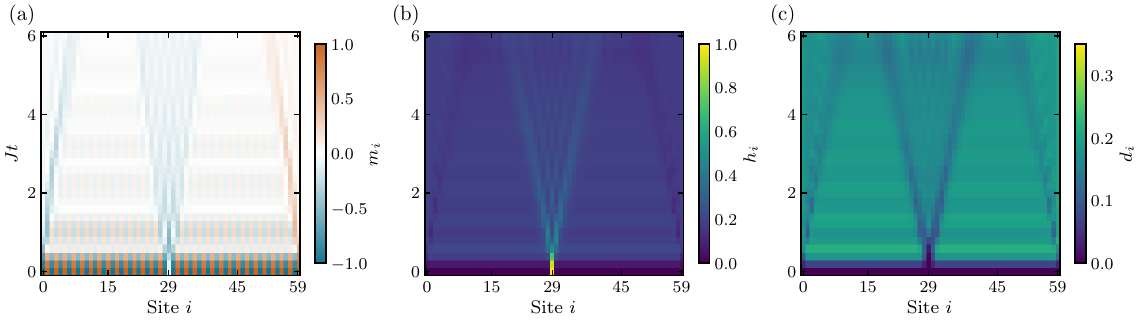}
\caption{\textbf{Spin and charge dynamics of the 60-site chain with a vacancy.}
We show the spatially resolved spin, holon and doublon densities obtained with CCS using coherent intervals of width $W=14$ for the chain initialized with a vacancy at site 29.}
\label{fig:vacancy_maps}
\end{figure*}

In addition to the occupation dynamics shown in Fig.~\ref{fig:vacancy}, in Fig.~\ref{fig:vacancy_maps} we show the spatially resolved spin, holon and doublon densities obtained with CCS for the 60-site chain initialized with a vacancy. All three quantities are calculated from the same set of occupation correlators obtained using coherent intervals of width $W=14$. While we find good agreement with the experimental results for the six occupation trajectories considered in the main text, the accuracy of the spatially resolved densities cannot be assessed in the absence of the corresponding reference data.

\end{document}